\documentclass[groupedaddress,prl,twocolumn,showpacs,amsmath,amssymb, amsfonts,10pt,superscriptaddress,noeprint,floatfix,nobibnotes]{revtex4-2}

\usepackage[T1]{fontenc}
\usepackage{graphicx}
\usepackage{enumitem}
\usepackage{amsmath}
\usepackage{amsfonts}
\usepackage{amssymb}
\usepackage{mwe}
\usepackage{color}
\usepackage[dvipsnames]{xcolor}
\usepackage{bm}
\usepackage{soul}
\usepackage[normalem]{ulem}
\usepackage[colorlinks,bookmarks=false,urlcolor=blue,citecolor=blue,linkcolor=blue]{hyperref}
\usepackage[capitalise]{cleveref}
\usepackage{comment}
\usepackage{braket}
\usepackage[normalem]{ulem}

\renewcommand {\phi}{{\varphi}}

\begin{document}

\title{Resolving Higgs–Goldstone coupling with two-dimensional spectroscopy}

\author{Ekaterina Vlasiuk}
\email{vlasiuk@thphys.uni-heidelberg.de}
\affiliation{Institute for Theoretical Physics, Heidelberg University, 69120 Heidelberg, Germany}

\author{Alex Gomez-Salvador}
\affiliation{Institute for Theoretical Physics, ETH Z\"urich, 8093 Z\"urich, Switzerland}
\affiliation{Rudolf Peierls Centre for Theoretical Physics, University of Oxford, Oxford, OX1 3PU, United Kingdom}

\author{Eugene Demler}
\affiliation{Institute for Theoretical Physics, ETH Z\"urich, 8093 Z\"urich, Switzerland}

\begin{abstract}
Understanding the interactions and decay processes of collective excitations is a central challenge in quantum many-body physics. A paradigmatic example is the coupling between amplitude (Higgs) and phase (pseudo-Goldstone) modes, which results in the resonant decay of the former into pairs of the latter. Here, we demonstrate that two-dimensional spectroscopy can isolate this decay channel through a characteristic rephasing echo, providing a direct probe of the interaction between amplitude and phase excitations. As a concrete realization, we consider a two-dimensional bilayer antiferromagnet, whose low-energy physics is described by an effective O(N) field theory. Within this framework, we identify the contribution to the third-order nonlinear response responsible for the echo signal and demonstrate that this protocol distinguishes Higgs decay into pseudo-Goldstone pairs from other broadening mechanisms via the asymmetry of the echo peak. We further show how this provides access to the coupling strength between the modes. 
\end{abstract}

\maketitle

\section{Introduction}

In many areas of physics, collective excitations emerge at low energies whose properties differ fundamentally from those of the underlying microscopic degrees of freedom. Despite their complexity, these excitations can often be described by effective theories that are considerably simpler than the original microscopic models~\cite{Burgess2007}. A canonical example is Chiral Effective Field Theory (Chiral EFT)~\cite{Weinberg1979, Bernard2007, Scherer2002}. The full Quantum chromodynamics (QCD)~\cite{Navas2024} is formulated for quarks and gauge fields, while Chiral EFT describes the relevant low-energy particles: the pseudo-Goldstone bosons (pions, kaons, etas, collectively known as the light mesons) and nucleons (protons, neutrons). Chiral EFT is formulated using the Low-Energy Constants Parameters, which determine interactions between the light mesons, as well as their interactions with nucleons~\cite{Gasser1984}. Because of the non-perturbative nature of QCD, it is challenging to compute the Low-Energy Constants Parameters from first principles. A standard approach is to determine them experimentally by analyzing collisions in accelerators~\cite{Colangelo2001}.

The same principle extends to many-body systems of electrons and ultracold atoms~\cite{Zache2020, Prfer2020}, where microscopically different systems share a universal low-energy behavior. O(N), SU(N), and related effective field theories describe systems ranging from quantum magnets~\cite{Sachdev2011, Tsvelik2007,Auerbach1994} and fermionic matter~\cite{Cazalilla2014} to spinor Bose condensates~\cite{Kawaguchi2012} and quantum-dot ladders~\cite{Chou2026, Burkard1999, morozova2026}.  In the ordered regime, fluctuations of the order parameter give rise to low-energy collective excitations in the form of Goldstone and Higgs modes.
Conventional spectroscopic techniques, such as neutron~\cite{Jain2017}, Raman~\cite{Souliou2017} and X-ray scattering~\cite{Braicovich2010,Kim2012} in solids, Bragg~\cite{Bissbort2011, Lonard2017} and lattice-modulation~\cite{Endres2012} spectroscopy in ultracold atomic systems, provide access to the excitation spectra of Goldstone and Higgs modes. However, directly probing the interactions between these collective excitations remains a significant experimental challenge. Traditionally, these interactions have been inferred indirectly through measurements of collective-mode lifetimes. Such measurements, however, cannot unambiguously isolate the effects of mode coupling, as other processes may also contribute to spectral broadening. Examples include disorder scattering in solids and inhomogeneous trapping potentials in ultracold atomic systems~\cite{Liu2015}. Developing spectroscopic methods capable of selectively probing Higgs–Goldstone interactions is therefore of considerable importance.

Nonlinear multidimensional spectroscopy~\cite{Liu2025Review,Huang2026} has recently emerged as a powerful probe of quantum matter, revealing information inaccessible to conventional linear-response measurements. Its applications range from disentangling disorder and spectral broadening~\cite{Liu2024,salvador2025_1,Parameswaran2020,salvador2025} to resolving Higgs and condensate dynamics~\cite{Mootz2022,Katsumi2024,Puviani2024,Katsumi2025,Chen2026}, spinon continua~\cite{Wan2019,Hart2023,Watanabe2024,Srivastava2026}, and collective-mode fluctuations beyond mean-field theory~\cite{Salvador2024}. More broadly, it has provided new insights into microscopic interactions, magnon correlations, and nonlinear mode coupling in both solids and ultracold atomic systems~\cite{Sim2023,Lu2017,Zhang2024,Zhang2024_2,DeSantis2026,Wang2023, fava2023divergent,fava2024longtimedivergencesnonlinearresponse, Mootz2024}. 
An especially important, yet largely unexplored, case is that of coupled collective modes, with interacting Higgs and Goldstone excitations providing a paradigmatic example.

In this Letter, we demonstrate how nonlinear multidimensional spectroscopic techniques can be used to characterize the interactions between the Higgs and Goldstone-like modes. As a representative example, we consider a bilayer antiferromagnet,  whose low-energy dynamics are described by an O(N) field theory~\cite{Podolsky2011, Podolsky2012, Gazit2013, Ranon2014, Rose2015, Pekker2014}. This system supports a Higgs mode coupled to pairs of (pseudo-) Goldstone excitations and provides a controlled, and physically relevant setting in which the pseudo-Goldstone mass can be tuned. 
We first establish the rephasing and non-rephasing signatures of a two-particle continuum within a minimal bosonic field model, complementary to earlier studies of spinon spectroscopy~\cite{Hart2023}. We then extend the theory to the problem of the coupled modes. We show that, in the full Higgs–Goldstone problem,  the third-order nonlinear response exhibits a characteristic rephasing resonance, whose shape is controlled by the Higgs decay rate and by the linewidth of pseudo-Goldstones. In the limit of sharp pseudo-Goldstones, the elongation of this feature provides a direct measure of the Higgs decay rate into pseudo-Goldstone pairs. Although reminiscent of disorder-induced rephasing~\cite{salvador2025}, the echo underlying mechanism is fundamentally different, originating from dynamical mode coupling rather than static disorder. 
Importantly, the emergent asymmetry of the rephasing peak in the presence of other decay channels allows to disentangle the pair decay from other broadening mechanisms. 
Finally, the non-rephasing peak provides an additional probe of pseudo-Goldstone mode excitation.

\begin{figure} [h] 
\centering
\includegraphics[width=8.5cm] {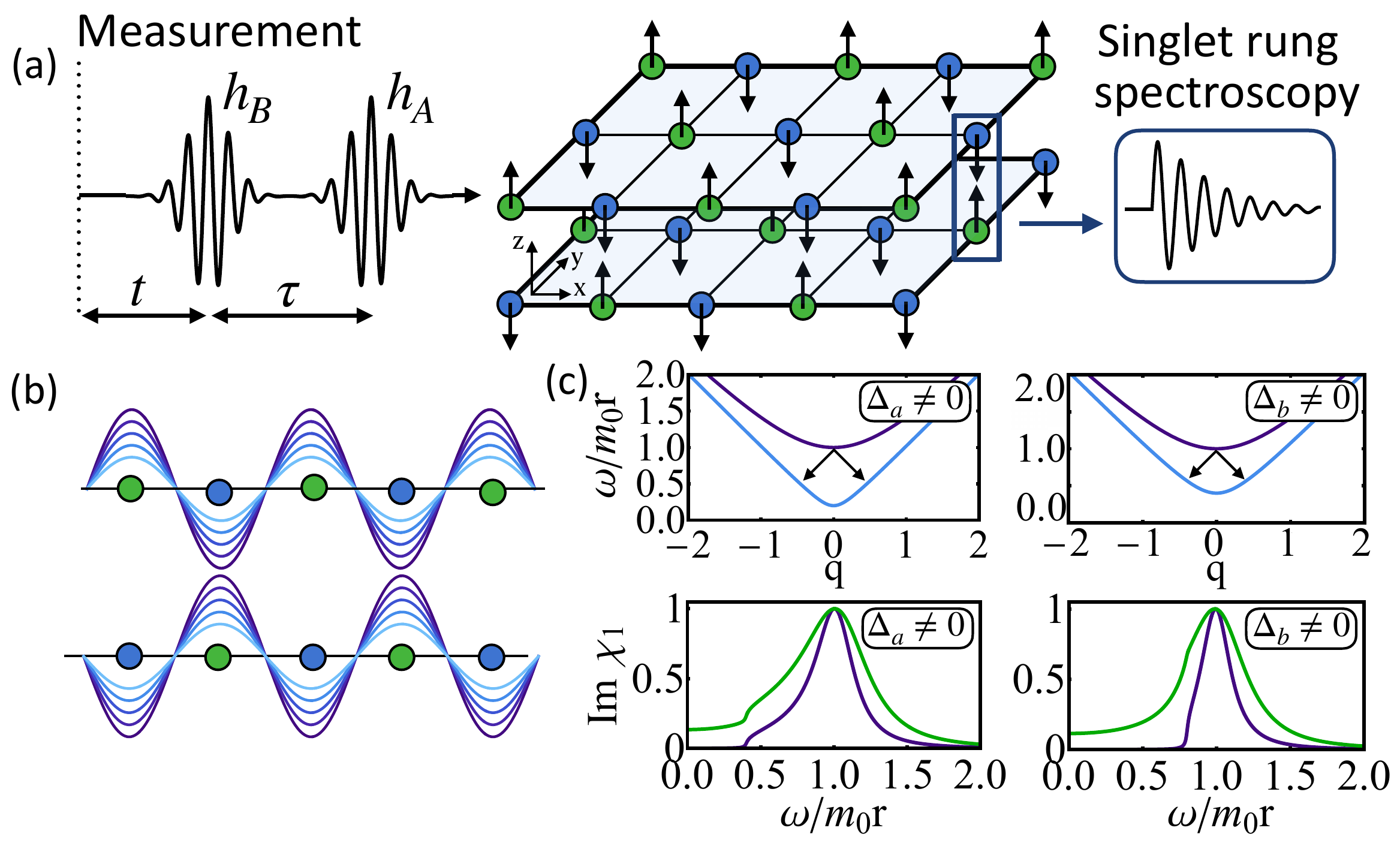}
\caption{\textbf{Two-dimensional spectroscopy of the bilayer antiferromagnet.} (a) Schematic illustration of a two-dimensional bilayer antiferromagnet driven by a sequence of external perturbations with amplitudes $h_A$ and $h_B$ separated by a delay time $\tau$. The measurement is performed at a time $t$ after the arrival of the second pulse, allowing access to the nonequilibrium spin dynamics induced by the two-pump sequence.  The resulting spin dynamics is probed using singlet rung spectroscopy, which locally measures the magnetic response on a selected rung. 
(b) Schematic illustration of the driving protocol (see Eq.~\eqref{driving1}), which allows one to selectively excite the Higgs mode. (c) Collective excitations in a two-dimensional bilayer antiferromagnet (above) and the linear response $\text{Im}(\chi_1)$ of the Higgs mode (below). The dispersion of the Higgs mode is shown in dark purple while the dispersion of the pseudo-Goldstone modes is shown in blue. The dark purple curve in $\chi_1$ shows linear response of the Higgs mode due to the decay into the pseudo-Goldstone modes while the green curve shows the linear response measured in the experiment in the presence of additional broadening mechanisms.}
\label{model}
\end{figure}

\textbf{Model.---}
We consider the bilayer antiferromagnetic Heisenberg Hamiltonian on a square lattice (see Fig.~\ref{model}(a)), described by
\begin{multline}
    H=J_{xy}\sum_{l,<i,j>}\left(S^x_{l,i}S^x_{l,j}+S^y_{l,i}S^y_{l,j}\right)
    \\ +J \sum_i \left( S_{1,i}^xS_{2,i}^x + S_{1,i}^yS_{2,i}^y \right)\\
    + J_z\sum_{l,<i,j>}S^z_{l,i}S^z_{l,j}+\tilde{J} \sum_i S_{1,i}^z S_{2,i}^z\:.
\end{multline}
Here, $\mathbf{S}_{l,i}$ denotes a spin operator at site $i$ in layer $l={1,2}$, and $\langle i,j\rangle$ runs over nearest neighbors within each layer. We parametrize the anisotropy by $\Delta_1$ and $\Delta_2$, such that $J_z = J_{xy} + \Delta_1$ and $\tilde{J}=J+\Delta_2$. For $\Delta_1 =\Delta_2= 0$ the Hamiltonian is isotropic and exhibits global SO(3) symmetry. A finite $\Delta_1 \neq 0$ or  $\Delta_2 \neq 0$ explicitly breaks this symmetry down to SO(2). The model admits three regimes.  In the strong interlayer coupling limit $J$, $\tilde{J}$$ \gg J_z$, $J_{xy}$ the interlayer singlets are formed, resulting in a disordered (dimer) phase without magnetic long-range order. If $J_{xy} \gg J$, $\tilde{J}$, $J_z$ the Neel order is formed in the xy plane, if $J_{z} \gg J$, $\tilde{J}$, $J_{xy}$ the spins order antiferromagnetically in the z direction~\cite{Su2020}. In this letter we focus on the easy-axis anisotropy ($\Delta_1>0$, $\Delta_2>0$), where spin alignment along $z$ is energetically favored. This model captures both conventional solid-state antiferromagnets~\cite{Do2021} and their synthetic realizations in ultracold atomic~\cite{Gall2021, Jepsen2020, GuardadoSanchez2021, GuardadoSanchez2018, Duan2003, Trotzky2008, Eckert2007} and molecular systems~\cite{Gorshkov2011, Barnett2006, Micheli2006, Zhu2025, lu2026}. An SU(2)-symmetric Heisenberg-type model can also be realized using the attractive Fermi–Hubbard model at half filling~\cite{Hartke2023, oreg2026, Mitra2017}. In this case, an experimentally realizable time-dependent staggered density potential~\cite{Walter2023} not only explicitly breaks the pseudospin SU(2) symmetry, favoring charge-density-wave order, but also provides the analogue of staggered magnetic field needed for implementing dynamics considered in this paper.

\begin{figure*} [t]
\centering
\includegraphics[width=18cm] {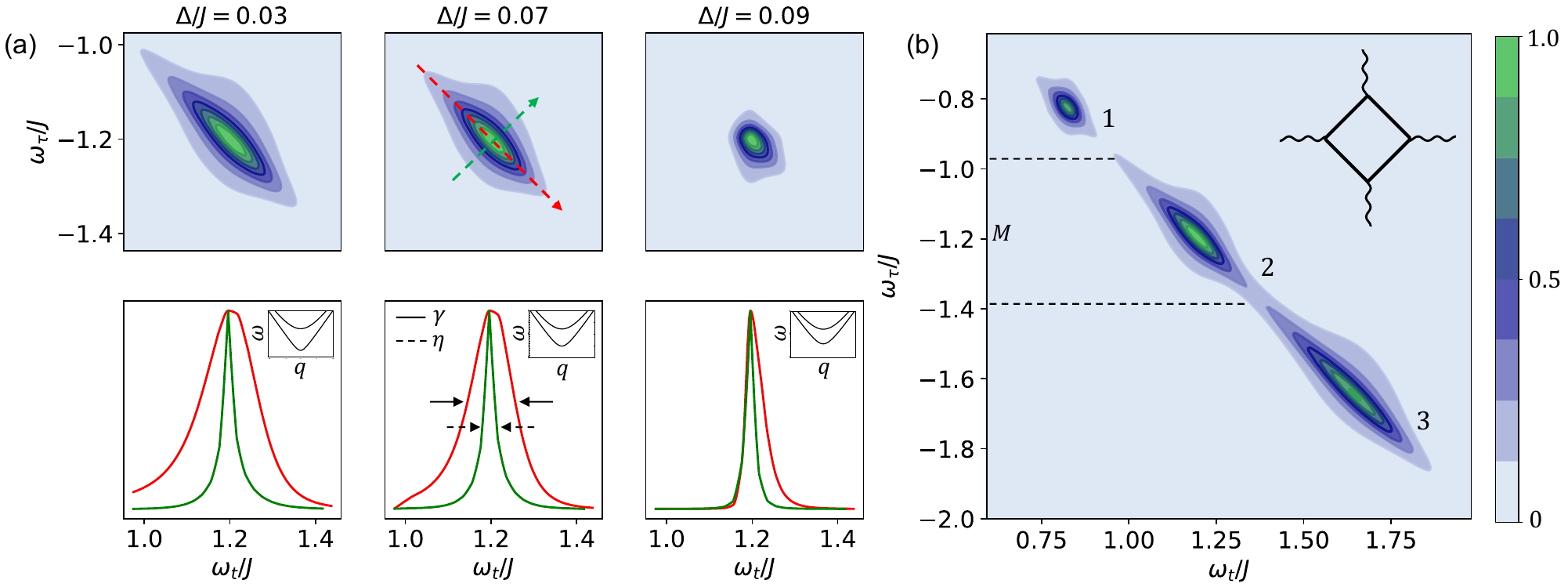}
\caption{\textbf{Rephasing peak.}
(a) 2D maps of the rephasing signal for different values of the anisotropy parameter $\Delta$ (above) and the corresponding diagonal and antidiagonal cuts (below).
For small $\Delta$ (left panel), the Higgs mode lies well above the pseudo-Goldstone continuum, leading to an elongated (along the $-\omega_t =\omega_{\tau}$ diagonal) rephasing ridge heralding the strong decay into phase modes. As $\Delta$ increases, the pseudo-Goldstone gap grows and the peak becomes sharper as there are less available states satisfying the condition $2m<M$, where $m^2=\Delta/J_{xy}$.
The width of the rephasing peak in the perpendicular direction (the green cut) is defined by the phenomenological damping of pseudo-Goldstone modes $\eta/J=0.005$. 
The linewidth $\gamma$ of the peak along the diagonal $-\omega_t=\omega_\tau$ (red cut) encodes the finite lifetime of the Higgs mode due to its decay into pseudo-Goldstone modes.
The parameter $\delta$, which measures the distance from the critical point and controls the Higgs mass, is chosen to be $\delta = 3/128$. The ratio of the interaction constants is given as $J_{z}/J=\sqrt{1/z^2+\delta_c(\Delta)+\delta}$. The insets on the lower panel show the dispersions of the Higgs and pseudo-Goldstone modes. (b) The evolution of the rephasing peak for different coupling constant $J_z$ while the anisotropy $\Delta$ is fixed. As $J_z$ increases, the Higgs mass $M=m_0r$ grows and the rephasing peak moves along the diagonal $-\omega_t=\omega_{\tau}$. The anisotropy and the phenomenological decay rate of the pseudo-Goldstone modes are fixed to $\Delta/J=0.04$ and $\eta/J=0.005$, respectively. The values of the interaction constant $J_z$ are 1) $J_z/J=0.35$, 2) $J_z/J=0.367$, and 3) $J_z/J=0.395$. The peaks are normalized by their maxima. The inset shows a schematic representation of the Feynman diagram responsible for the rephasing peak in the third-order nonlinear response.} \label{rephasing_peak_anisotropy_1}
\end{figure*}

In the long-wavelength limit the Hamiltonian is mapped on the relativistic $O(N)$ field theory model~\cite{vanDuin1997, Podolsky2011,Su2020} with $N=3$ (see the Supplemental Material~\cite{SM}).
The real-time action in the case of small anisotropy $\Delta_1$, $\Delta_2$ reads as
\begin{multline} \label{action}
    S= \frac{1}{2g}\int d^Dx \Bigg[(\partial_{0}\mathbf{\Phi})^2-\sum_{\alpha=1}^d(\partial_{\alpha}\mathbf{\Phi})^2 \\
    - \frac{m_0^2}{4 N}\left(|\mathbf{\Phi}|^2-N\right)^2-\frac{A}{2}\sum_{i=2}^N\mathbf{\Phi}_i^2\Bigg]\:,
\end{multline}
where $A=2\Delta/J_{xy  }$ with $\Delta$ denoting a linear combination of $\Delta_1$, $\Delta_2$ and $\mathbf{\Phi}$ is the N-component vector field. Throughout this work, we consider $d=2$ spatial dimensions, corresponding to spacetime dimension $D=d+1=3$. In the Neel ordered phase the order parameter can be parametrized as $\mathbf{\Phi}=(r\sqrt{N}+\sigma,\boldsymbol{\pi})$, which reflects that the saddle point solution $\sqrt{N}$ is suppressed by quantum fluctuations. The fluctuations $\sigma$ and $\boldsymbol{\pi}$ correspond to the Higgs mode and $N-1$ pseudo-Goldstone modes, respectively. The connection between the parameters in field theoretical description and the microscopic physics is  discussed in \cite{SM}. Rewriting the action in the Higgs field $\sigma$ and the pseudo-Goldstone fields $\boldsymbol{\pi}$~\cite{SM} it can be seen that it contains a term $\propto \int_C dt\int d^dr \sigma\:\boldsymbol{\pi}^2$ which captures the decay of the Higgs mode into the pseudo-Goldstone modes.

In general, the Cartesian longitudinal fluctuations $\sigma$ are not identical to 
the true radial Higgs fluctuations~\cite{SM,Podolsky2011, Gazit2013, Rose2015}. However, in the case of finite anisotropy $\Delta$ it is a valid approximation as the pseudo-Goldstone mass provides an infrared cutoff preventing the divergence of the correlator of the $\sigma$-field which was a subject of the main concern in the initial studies~\cite{Podolsky2011, Rose2015}. Therefore, in our work we intentionally choose to consider the case of finite anisotropy. Extension of this analysis to the case of gapless Goldstone modes will be presented elsewhere.

Our objective is to investigate the third-order nonlinear response of the Higgs mode, which we drive using a staggered ($\pi$,$\pi$) magnetic field applied along the $z$-axis, with a spatially uniform, time-dependent amplitude $h(t)$. Therefore, the coupling Hamiltonian reads 
\begin{equation}
H_{\text{drive}}=\sum_j h(t)(-1)^{j} (S^z_{1,j}-S^z_{2,j})\:.\label{driving1}
\end{equation}
A time-dependent staggered magnetic field was previously proposed for the adiabatic preparation of antiferromagnetically ordered states in optical lattices~\cite{Sorensen2010} motivated by experiment in~\cite{Lee2007}. Here, we use such a field as a drive to excite the Higgs mode.
In the bond-operator language  \cite{Sachdev1990, Sommer2001, Su2020} $S^z_{1,j}-S^z_{2,j}=s_j^{\dagger}t_{j0}+t_{j0}^{\dagger}s_j$ where $s_j$ and $t_{j0}$ are the singlet operator and the triplet operator with the zero projection on the z axis, respectively. The Higgs mode corresponds to oscillations between the singlet state $s_j$ and the triplet state $t_{j0}$. The specific structure of the driving term, which directly couples these two states, ensures that the perturbation selectively excites the Higgs mode. One can draw the same conclusion by mapping the bond operator formalism to the field theoretical description ~\cite{SM}, resulting in
$ S_{drive}[\sigma,j] =\int_C dt \int d^d\mathbf{r}\: j \sigma$. These driven singlet–triplet oscillations could be probed in a cold-atom realization through time-resolved measurements on individual rungs, using techniques developed for quantum gas microscope~\cite{Greif2013,Hirthe2023,Sompet2022}.

Of particular interest is the decay of the Higgs mode into pairs of low-energy pseudo-Goldstone excitations~\cite{Endres2012}. In linear response, however, this decay channel cannot in general be disentangled from other relaxation mechanisms contributing to the Higgs linewidth. These may include, for instance, decay into other degrees of freedom, such as lattice vibrations (phonons), as well as disorder-induced relaxation. Here, we propose a nonlinear spectroscopic protocol that selectively isolates the contribution associated with Higgs decay into pseudo-Goldstone pairs. The key idea is that higher-order response functions retain information about distinct dynamical pathways, allowing decay processes that are indistinguishable in linear response to be separated.

\textbf{2D spectroscopy.---}
We implement the standard 2D spectroscopy protocol, where the driving field $h(t)$ consists of two identical excitation pulses, labeled $h_A$ and $h_B$, separated by a time delay $\tau>0$. After the second pulse, the system evolves freely during a time $t$, after which the Higgs mode response $\braket{\sigma(t,\tau)}$ is measured. 
We are interested in the perturbative third-order nonlinear response which is proportional to $h_A^2h_B$ and $h_Ah_B^2$.
For the idealized case of the Dirac delta function pulses, the signal is equal to the third-order susceptibility~\cite{SM}: $\braket{\sigma(t,\tau)}_{h_Ah_B^2}(t,\tau)= 3\chi^{(3)}(t+\tau,t,t)$ and $\braket{\sigma(t,\tau)}_{h_A^2h_B}(t,\tau)= 3\chi^{(3)}(t+\tau,t+\tau,t)$, where $\chi^{(3)}$ is a symmetrized function of the arguments.
To compute the third-order susceptibility, we employ the Keldysh formalism and evaluate $\chi^{(3)}$ perturbatively in the interaction constant that couples the Higgs and pseudo-Goldstone modes. The nonlinear process underlying the Higgs–Goldstone echo is closely related to the previously discussed rephasing mechanism of pair continua~\cite{Hart2023,Wan2019}. Unlike in conventional pair-continuum systems, where the external perturbation directly excites pairs of quasiparticles, here it drives the Higgs mode, which subsequently decays into pseudo-Goldstone pairs. The corresponding third-order nonlinear response $\chi^{(3)}$ can therefore be related to the direct pair response $\tilde{\chi}^{(3)}$ by dressing the latter with external Higgs propagators that act as frequency-dependent filters. Equivalently, $\tilde{\chi}^{(3)}$ corresponds to the relevant contribution to $\chi^{(3)}$ with its external Higgs legs amputated~\cite{SM}.

The pair response $\tilde{\chi}^{(3)}(\omega_t,\omega_{\tau})$ exhibits a characteristic rephasing ridge along $-\omega_t=\omega_{\tau}$, emerging at the two-particle threshold $-\omega_t=\omega_{\tau}=2m$. This feature originates from the coherent rephasing of pairs of pseudo-Goldstone excitations and extends along the diagonal, reflecting the continuum of two-particle states with energies $2\varepsilon_k$. It therefore provides a direct spectroscopic signature of the underlying pair continuum.

In the physical response $\chi^{(3)}(\omega_t,\omega_{\tau})$, the Higgs propagators filter this continuum, selectively enhancing processes resonant with the Higgs mode. As a result, the extended rephasing ridge is reshaped into a localized peak whose spectral profile reflects the decay of the Higgs mode into pseudo-Goldstone pairs. In particular, its extent along the rephasing diagonal provides a measure of the corresponding decay rate, while the asymmetry of the peak discussed below allows this decay channel to be distinguished from other sources of Higgs broadening. The resulting spectral structure thus provides direct access to the Higgs–pseudo-Goldstone interaction beyond what can be inferred from conventional linewidth measurements.

This behavior is illustrated in Fig.~\ref{rephasing_peak_anisotropy_1}(a), which shows the rephasing sector of the two-dimensional spectrum for different values of the anisotropy parameter $\Delta$. For small anisotropy (left panel), the pseudo-Goldstone modes are nearly gapless and provide a large phase space for the decay of the Higgs excitation and, consequently, the rephasing peak becomes strongly elongated along the diagonal $-\omega_t=\omega_{\tau}$. As $\Delta$ increases while the distance from the phase transition is fixed, the anisotropy opens a gap in the pseudo-Goldstone spectrum, progressively reducing the available decay phase space. This reduction manifests itself as a narrowing of the diagonal feature and a gradual localization of the peak. Eventually, when the pseudo-Goldstone gap becomes sufficiently large, the resonant decay channel closes ($2m>M$) and the Higgs mode becomes long-lived. In this regime the nonlinear spectrum collapses into a sharp peak centered near the Higgs resonance frequency~\cite{Note1}. 

\begin{figure} [t] 
\centering
\includegraphics[width=8.5cm] {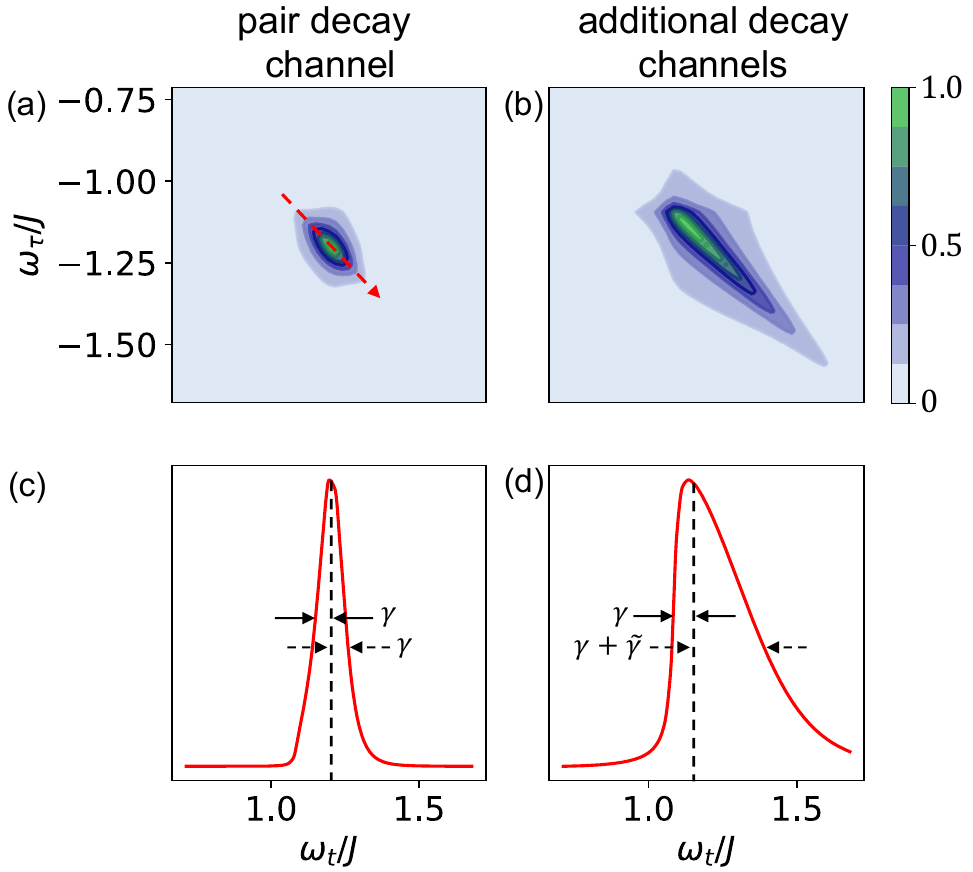}
\caption{\textbf{Rephasing peak in the presence of additional  decay channels.} (a),(c) When Higgs decay into pseudo-Goldstone pairs is the only available channel, the antidiagonal cut through the rephasing peak is approximately symmetric. (b),(d) Additional decay channels introduce an asymmetry, broadening the peak toward higher frequencies while leaving its low-frequency width essentially unchanged. The solid and dashed horizontal arrows indicate the low- and high-frequency half-widths of the peak, respectively. $\gamma$ denotes the broadening associated with Higgs decay into pseudo-Goldstone pairs, while $\tilde{\gamma}$ accounts for other additional decay channels. Parameters are $\Delta/J=0.08$, $\delta=3/128$, and $\eta/J=0.01$.} \label{rephasing_peak_assymetry}
\end{figure}

We also track the evolution of the rephasing peak within the broken phase as a function of $J_z$, i.e., the distance from the phase transition, while keeping $\Delta$ fixed (see Fig.~\ref{rephasing_peak_anisotropy_1}(b)). As the system moves deeper into the broken phase, the Higgs mass increases, and the rephasing peak shifts along the diagonal $-\omega_t=\omega_{\tau}$. At $J_z/J=0.35$, resonant Higgs decay into pseudo-Goldstone pairs is weak, resulting in a sharp rephasing peak. For larger values of $J_z$, resonant decay channels open, causing the rephasing peak to broaden and elongate along the diagonal $-\omega_t=\omega_{\tau}$. From the rephasing spectrum (Fig.~\ref{rephasing_peak_anisotropy_1}), we can estimate the Higgs mass $m_0r$, the Goldstone mass $m$, and the lifetimes of both modes. The half width at half maximum (HWHM) $\gamma$ of the cut along the rephasing peak sets the Higgs lifetime associated with decay into Goldstone pairs ($\propto 1/\gamma$). The HWHM $\eta$ of the perpendicular cut sets the Goldstone lifetime ($\propto 1/\eta$). Together, these measurements allow us to estimate the coupling constant $g$ from $\gamma \approx -g\:\text{Im}\Sigma(m_0r)/4m_0r$ where $\Sigma(m_0r)$ depends on $g$~\cite{SM}. The protocol also allows us to extract the Higgs mass with greater precision than in the conventional linear response as the elongated peak along the diagonal $-\omega_t=\omega_{\tau}$ can be projected on the $x$ and $y$ axes.

We have checked that including the diagrams associated with another resonant interaction $\propto \int_C dt\int d^dr \: \sigma^2\:\boldsymbol{\pi}^2$ leaves the rephasing peak generated by $\propto \int_C dt\int d^dr \: \sigma \:\boldsymbol{\pi}^2$ coupling intact (see~\cite{SM}), confirming that the rephasing peak is robust within the full response of the $O(N)$ field theory model.

So far, we have considered only the coupling of the Higgs mode to pseudo-Goldstone modes. In general, however, additional decay channels may be present, which we model phenomenologically through an additional contribution to the Higgs-mode self-energy. In linear response, these processes lead to additional symmetric broadening of the Higgs resonance, making it impossible to disentangle the different contributions to its linewidth. Two-dimensional spectroscopy provides a way to separate them through the asymmetry of the rephasing peak along the antidiagonal. To demonstrate this separation, we calculate the rephasing response with and without the additional self-energy contribution and compare antidiagonal cuts through the Higgs peak (see Fig.~\ref{rephasing_peak_assymetry}). We find that additional decay channels broaden the peak toward higher frequencies while leaving its low-frequency width essentially unchanged. Consequently, the low-frequency width probes decay into pseudo-Goldstone pairs, whereas the high-frequency width reflects the total Higgs decay rate. This separation originates from the pseudo-Goldstone pair-excitation threshold at $2m$, which bounds the extension of the rephasing ridge toward lower frequencies. In~\cite{SM}, we analyze the non-rephasing response of a simplified two-mode model, showing how a peak associated with pair excitation of the lower-energy modes emerges with increasing coupling strength allowing identification of the effective interaction strength, and discuss its visibility in the full Higgs--Goldstone model.

\textbf{Conclusion.---}
In conclusion, we have proposed a nonlinear two-dimensional spectroscopy protocol that directly probes the interaction between amplitude (Higgs) and phase (pseudo-Goldstone) collective modes in ordered quantum matter. Using a bilayer antiferromagnet described by an O(N) field theory as a representative system, we demonstrated that the third-order response contains a characteristic rephasing resonance whose shape is controlled by the decay of the Higgs mode into pairs of pseudo-Goldstone excitations.

The proposed protocol overcomes a central limitation of conventional linear spectroscopy, which reveals only the overall linewidth of the Higgs resonance, while the two-dimensional spectroscopy isolates the specific decay channel associated with Higgs–Goldstone coupling. In particular, the elongation of the rephasing peak and its asymmetry in the presence of other decay channels provides a spectroscopic measure of the Higgs lifetime originating from decay into pseudo-Goldstone modes.
By tuning the interaction anisotropy, which progressively gaps the pseudo-Goldstone spectrum and reduces the phase space available for pair decay, we demonstrated the sensitivity of the extended echo ridge to the decay process. Crucially, we showed how this sensitivity can be exploited to quantitatively estimate the Higgs–Goldstone interaction strength.

In general, our results establish two-dimensional spectroscopy as a powerful tool for studying interacting collective excitations in quantum many-body systems. The approach can also be extended to other platforms hosting coupled collective modes, and, in particular, amplitude and phase modes, including quantum magnets, multiband superconductors, superfluids, insulators, charge-density-wave materials, and ultracold atomic systems, opening new opportunities for disentangling interaction and decay processes in strongly correlated matter.

\textbf{Acknowledgements.---}We thank I. Bloch, A. Bohrdt, F. Grusdt, I. Morera and R. Schmidt for useful discussions. E. V. acknowledges support by the Deutsche Forschungsgemeinschaft under Germany's Excellence Strategy EXC 2181/1 - 390900948 (the Heidelberg STRUCTURES Excellence Cluster), and CRC 1225 ISOQUANT, project-ID 273811115. E. D. and A.G.S acknowledge funding from the Swiss State Secretariat for Education, Research and Innovation (contract number UeM019-1), NCCR Precision, a National Centre of Competence in Research funded by the Swiss National Science Foundation grant 51AU-0\_229299, and the SNSF Sinergia grant CRSII--222792. The authors acknowledge the use of ChatGPT (OpenAI) for language editing of the manuscript.

\bibliography{bibliography}

\end{document}


\title{Supplemental Material for \\ `Resolving Higgs–Goldstone coupling with two-dimensional spectroscopy'} 

\author{Ekaterina Vlasiuk}
\affiliation{Institute for Theoretical Physics, Heidelberg University, 69120 Heidelberg, Germany}

\author{Alex Gomez-Salvador}
\affiliation{Institute for Theoretical Physics, ETH Z\"urich, 8093 Z\"urich, Switzerland}
\affiliation{Rudolf Peierls Centre for Theoretical Physics, University of Oxford, Oxford, OX1 3PU, United Kingdom}

\author{Eugene Demler}
\affiliation{Institute for Theoretical Physics, ETH Z\"urich, 8093 Z\"urich, Switzerland}

\maketitle

In this Supplemental Material we provide further information and details on our calculations leading to the results presented in the main text of our work. Specifically,  in Sec.~\ref{sec:O(N)fieldtheory} we derive the O(N) field theory for a bilayer antiferromagnet. 
In Sec.~\ref{sec:micropar} we establish the relation between the Higgs mass in the O(N) field theory and the microscopic parameters. In Sec.~\ref{sec:driving} we discuss the driving with a staggered magnetic field. In Sec.~\ref{sec:3rdresp} we discuss the third-order nonlinear response to two driving pulses, while in Sec.~\ref{sec:resppair} we present the nonlinear response of a pair-driven scalar field. In Sec.~\ref{sec:Higgsresp} we discuss the Higgs-driven response of the O(N) field theory. In Sec.~\ref{sec:nonrephresp} we analyze the non-rephasing response of a simplified two-mode model, showing how a peak associated
with pair excitation of the lower-energy modes emerges
with increasing coupling strength allowing identification
of the effective interaction strength, and discuss its visibility in the full Higgs–Goldstone model. In Sec.~\ref{app:longitudinal_goldstone_largeN} we discuss the longitudinal and radial parameterizations of the order parameter and the emergent singularities, setting the basis for going to the gapless Goldstone limit. Finally, in Sec.~\ref{sec:robust} we discuss the robustness of the rephasing ridge against additional resonant processes. 

\section{Derivation of O(N) field theory for bilayer antiferromagnet}\label{sec:O(N)fieldtheory}
In this section we review the derivation of  Ref.~\cite{vanDuin1997} and extend it to weakly anisotropic intralayer exchange. The corresponding derivation for anisotropic interlayer exchange proceeds analogously.
We begin with the microscopic Hamiltonian 
\begin{equation}
\begin{gathered}
    H=J_{xy}\sum_{l,<i,j>}\left(S^x_{l,i}S^x_{l,j}+S^y_{l,i}S^y_{l,j}\right)
    + J_z\sum_{l,<i,j>}S^z_{l,i}S^z_{l,j} +J \sum_i \mathbf{S}_{1,i}\mathbf{S}_{2,i},
\end{gathered}
\end{equation}
with $J_z=J_{xy}+\Delta_1$ where $\Delta_1>0$ is the easy-axis anisotropy.\\
Our aim is to derive an effective theory for the long-wavelength dynamics. To this end, we introduce the sum and difference of the spins on each rung
\begin{equation}
    \begin{gathered}        \mathbf{S}=\mathbf{S}_1+\mathbf{S}_2\:,\\
    \tilde{\mathbf{S}}=\mathbf{S}_1-\mathbf{S}_2\:.
    \end{gathered}
\end{equation}
The expectation value of $\tilde{\mathbf{S}}$ describes the staggered magnetization, whereas that of $\mathbf{S}$
 describes the uniform magnetization.
To introduce the order parameter we need to calculate the average with respect to some state. A convenient choice is the following coherent state created by applying the rotation operator $R(\varphi, \theta, \theta_2,\psi)$ to the state $\ket{\chi}$ which form is chosen to underline the structure of the ground state

\begin{equation}
\begin{gathered}
    \ket{\Omega \tilde{\Omega}} =R(\varphi, \theta, \theta_2,\psi)\ket{\chi}= e^{i\phi S^z}e^{i\theta S^y}e^{i\theta_2 S^x}e^{i\psi \tilde{S}^y}\ket{\chi}\:,\\
    \ket{\chi}=\left(\cos\chi s^{\dagger} +\sin \chi t_z^{\dagger}\right)\ket{\text{vac}}\:,
\end{gathered} \label{CoherentState}
\end{equation}
where $s^{\dagger}$ and $t_z^{\dagger}$ create the singlet and $z$-triplet states. By changing $\chi$ one can control the excitation out of the ground state.\\
The averages with respect to the coherent state are then given by
\begin{equation}
\begin{gathered}
    \mathbf{\Omega}=\bra{\Omega \tilde{\Omega}}\mathbf{S}\ket{\Omega\tilde{\Omega}}= \sin2\chi \sin\psi (-\cos\theta\cos\phi,-\cos\theta\sin\phi,\sin\theta)\:,\\
    \tilde{\mathbf{\Omega}}=\bra{\Omega \tilde{\Omega}}\mathbf{\tilde{S}}\ket{\Omega\tilde{\Omega}}=\sin 2\chi \cos\psi \left[\cos \theta_2 \hat{\theta}(\theta,\phi)-\sin\theta_2\hat{\psi}(\phi)\right],
\end{gathered}
\end{equation}
where $\hat{\theta}$ and $\hat{\psi}$ are the units vectors, $\hat{\theta}=(\sin\theta \cos\phi, \sin \theta \sin\phi,\cos\theta)$ and $\hat{\phi}=(\sin\phi,-\cos\phi,0)$.
We introduce the new variables $\mathbf{O}=\mathbf{\Omega}/\sin2\chi$, $\tilde{\mathbf{O}}=\tilde{\mathbf{\Omega}}/\sin 2\chi$, so $O^2+\tilde{O}^2=1$.
Deriving the path integral in the standard way~\cite{Auerbach1994}, we obtain the real-time action 
\begin{equation}
    \begin{gathered}
        S=\int dt \left[\Phi(t)-\mathcal{V}(t)\right]\:,\\
        \Phi=-i \sum_i\bra{\Omega \tilde{\Omega}} \frac{\partial}{\partial t} \ket{\Omega \tilde{\Omega}}=\sum_i\sin 2\chi_i\sin\psi_i\left(\sin \theta_i \partial_t\phi_i+\partial_t\theta_{2i}\right)
        =-\sum_i \sin 2\chi_i\mathbf{O}_i \left(    \partial_t \left(\frac{\tilde{\mathbf{O}}_i}{\tilde{O}_i}\right)\times \frac{\tilde{\mathbf{O}}_i}{\tilde{O}_i}\right)\:,\\
         \mathcal{V}=\bra{\Omega \tilde{\Omega}} H \ket{\Omega \tilde{\Omega}}=\frac{J_{xy}}{2}\sum_{\braket{i,j}}\sin2\chi_i \sin 2\chi_j \left(O_i^x O_j^x+O_i^y O_j^y+\tilde{O}_i^x\tilde{O}_j^x+\tilde{O}_i^y\tilde{O}_j^y\right)\\
         +\frac{J_{xy}+\Delta_1}{2}\sum_{\braket{i,j}}\sin2\chi_i \sin 2\chi_j \left(O_i^z O_j^z+\tilde{O}_i^z\tilde{O}_j^z\right)+\frac{1}{4}J \sum_i\left(1-4\tilde{O}^2_i \cos^2\chi_i\right)\:.      
    \end{gathered}
\end{equation}
In the next step, we separate $\mathbf{O}$ and $\tilde{\mathbf{O}}$ into slow-varying order-parameter parts and rapidly fluctuating parts that are then integrated. As a result, we obtain
\begin{equation}
    \begin{gathered}
        \tilde{\mathbf{O}}_i =\eta_i\tilde{\mathbf{m}}_i+a\tilde{\mathbf{L}}_{\perp i} \:,\\
        \mathbf{O}_i= a\mathbf{L}_i\:.
    \end{gathered}
\end{equation}
The fluctuation $\tilde{\mathbf{L}}_{\perp i}$ is perpendicular to $\tilde{\mathbf{m}}_i$, $\eta_i =\pm 1$ depending on the sublattice. As we have the constraint $\mathbf{O}_i\cdot\tilde{\mathbf{O}}_i=0$ $\mathbf{L}_i$ is perpendicular to $\tilde{\mathbf{m}}_i$ and $\tilde{\mathbf{L}}_{\perp i}$. $a$ is the lattice constant.

As a result, by keeping terms only up to the second order in $a$, omitting the derivatives of fast-varying fluctuations  and using the constraint $O^2+\tilde{O}^2=1$, we obtain the action which includes the fluctuations. Integrating out the fluctuations then yields a continuum theory for $\tilde{\mathbf m}$ using the prescription $\sum_i \rightarrow a^{-d}\int d^dx$. Keeping terms to first order in the weak anisotropy $\Delta_1$, we redefine the coupling constant $g=N\tilde{g}=N/\sqrt{\rho_s^z \chi^z_{\perp}}$ with
$\chi_{\perp}=a^{-d}(J_z z-J)/(J_z^2z^2)$
and
$\rho_s = a^{2-d}(J_zz/4)(1-J^2/(J_z^2z^2))$
, rescale the field $\mathbf{\Phi}=\sqrt{N}\tilde{\mathbf{m}}$ and soften the constraint $|\mathbf{\Phi}|^2=N$ obtaining
\begin{equation} 
\begin{gathered}
    S= \frac{1}{2g}\int d^Dx \Bigg[(\partial_{0}\mathbf{\Phi})^2-\sum_{\alpha=1}^d(\partial_{\alpha}\mathbf{\Phi})^2 
    - \frac{m_0^2}{4 N}\left(|\mathbf{\Phi}|^2-N\right)^2-\frac{A}{2}\sum_{i=2}^N\mathbf{\Phi}_i^2\Bigg]\:,
\end{gathered}
\end{equation}
where $A = 2\Delta_1/J_{xy}$ $(a=1)$. For easy-axis anisotropy $A>0$. This term penalizes fluctuations perpendicular to the easy axis and therefore gaps the transverse modes.

Using the parametrization $\mathbf{\Phi}=(r\sqrt{N}+\sigma,\boldsymbol{\pi})$ for the order parameter, the O(N) field theory action can be rewritten in terms of the Higgs and pseudo-Goldstone fields as \cite{Podolsky2011,Su2020}
\begin{equation}
    \begin{gathered}
        S=S_0+S_A+S_C\:,\\
         S_0=\frac{1}{2g}\int d^Dx\Bigg[(\partial_{0}\sigma)^2-\sum_{\alpha=1}^d(\partial_{\alpha}\sigma)^2
+(\partial_{0}\boldsymbol{\pi})^2-\sum_{\alpha=1}^d(\partial_{\alpha}\boldsymbol{\pi})^2
         -m_0^2r^2\sigma^2-\frac{A}{2}\boldsymbol{\pi}^2\Bigg]\:,\\
        S_A=-\frac{m_0^2}{2g}\int d^Dx\left[\frac{r(\sigma^3+\sigma \boldsymbol{\pi}^2)}{\sqrt{N}}+\frac{(\sigma^2+\boldsymbol{\pi}^2)^2}{4N}\right]\:,\\
        S_C=-\frac{m_0^2(r^2-1)}{4g}\int d^Dx (2\sqrt{N}r\sigma+\sigma^2+\boldsymbol{\pi}^2)\:,
    \end{gathered} \label{action_SM}
\end{equation}
where $S_0$ is the free field action, $S_A$ are the anharmonic contributions,
$S_C$ is the counterterm.

\section{Relation between the Higgs mass in the O(N) field theory and microscopic parameters}\label{sec:micropar}

In the previous section, we related the field-theoretical parameters $g$ and $A$ to the microscopic parameters of the model. We now relate the Higgs mass to the microscopic couplings. Within the bond-operator approach, using the Holstein–Primakoff approximation and retaining fluctuations to quadratic order, the Higgs-mode dispersion is ~\cite{Su2020}
\begin{equation} \label{Higgs}
    \omega_H(\mathbf{k})=\sqrt{4J_z\left(4 J_z +\frac{J^2A_{\mathbf{k}}}{8J_z}\right)},
\end{equation}
where $A_{\mathbf{k}}=\cos k_x +\cos k_y$.
To extract the Higgs mass, we expand the dispersion around the antiferromagnetic ordering vector $\mathbf{Q}=(\pi,\pi)$. Close to $\mathbf{Q}$ we obtain
\begin{equation}
    \omega_H\approx\sqrt{\frac{J^2}{4}\left[q^2 +64\frac{J_z^2}{J^2}-4\right]}\:,
\end{equation}
where $\mathbf{k}=\mathbf{Q}+\mathbf{q}$.
The Higgs mass obtained from this approximation vanishes at the mean-field critical point $J_z/J=1/4$. However, once the interaction between the Higgs mode and the pseudo-Goldstone modes are included, the phase transition is shifted. In the field-theory description \cite{Su2020, Podolsky2011}, the transition occurs when
\begin{equation}
    r^2=1-\frac{g(J_{z}/J)}{g_c}=0\:,
\end{equation}
from which one can determine the condition for the critical coupling constant $J_z/J$.
For the space dimension $d=2$, $g_c=4\pi/(\sqrt{\Lambda^2+A/2}-\sqrt{A/2})$~\cite{Su2020}, where $\Lambda$ is the ultraviolet cutoff.
We determine the ultraviolet cutoff by analyzing the dispersion given by Eq.~\eqref{Higgs} and identifying the momentum range where they are approximately linear so the field theoretical description is valid. From the Taylor expansion of the dispersions around the ordering vector $Q=(\pi,\pi)$ we obtain the condition $q^2/12\ll 1$ , which suggests choosing $\Lambda=1$.

\begin{figure}[h!]
\centering
\includegraphics[width=8cm] {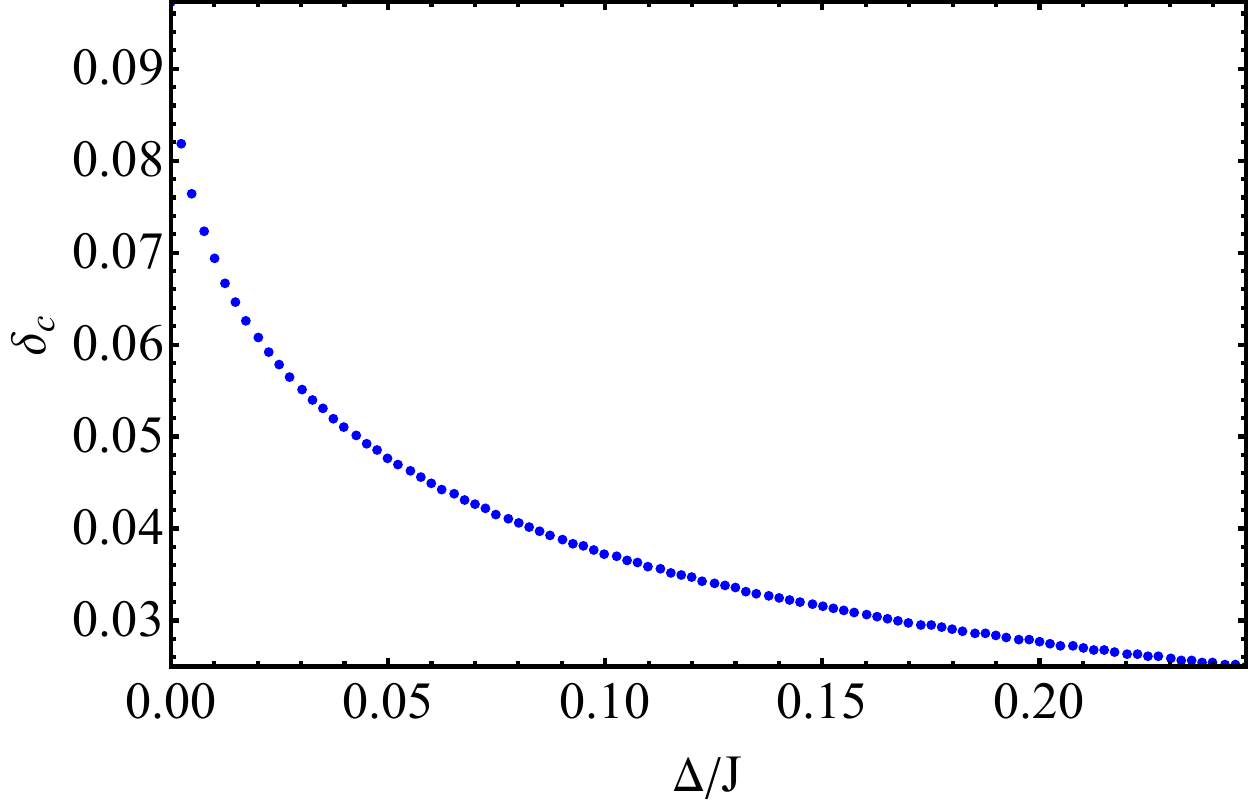}
\caption{Shift of the phase transition point $\delta_c $ due to the interaction between the Higgs mode and the Goldstone modes as a function of the easy-axis anisotropy $\Delta$. The shift is obtained from the field-theory critical-point condition.} \label{shift_vs_anisotropy}
\end{figure}

As the Higgs mass should vanish at the phase transition point, we introduce an additional shift to the Higgs mass above
\begin{equation}
    M=m_0r = \sqrt{64\frac{J_{z}^2}{J^2}-4 -64\:\delta_c}\:,
\end{equation}
where $\delta_c>0$ is determined from 
\begin{equation}
    r^2=1-\frac{g(J_z/J\rightarrow \sqrt{1/4^2 +\delta_c})}{g_c}=0\:.
\end{equation}
In Fig.~\ref{shift_vs_anisotropy} we show the dependence of the shift of the phase transition point $\delta_c$ on the anisotropy parameter $\Delta$. For the isotropic case we obtain $\delta_c \approx 0.097$ which corresponds to $J_z/J \approx 0.399$. We note that the field theoretical analysis gives a very close result to the quantum Monte Carlo calculation ($J_z/J \approx 0.397$)~\cite{Wang2006}.

\section{Driving by applying staggered magnetic fields}\label{sec:driving}
We apply a $z$-polarized magnetic field that is staggered between the two sublattices and couples to the difference between the layers.
\begin{equation}  \label{driving}
H_{\text{drive}}=\sum_j h(t)(-1)^{j} (S^z_{1,j}-S^z_{2,j})\:.
\end{equation}
Taking the expectation value in the coherent state introduced in Eq.~\eqref{CoherentState}, the spin operator can be related to the Higgs-mode as
\begin{equation}
    \bra{\Omega \tilde{\Omega}}\tilde{S}^z_j\ket{\Omega\tilde{\Omega}}=\tilde{\Omega}^z_j=\sin2\chi_j \: \tilde{O}^z_j=\sin2\chi_j (-1)^j\tilde{m}^z_j=\sin2\chi_j (-1)^j(\bar m +\sigma_j)\:.
\end{equation}
Substituting this relation into Eq.~\eqref{driving} and approximating $\chi_i$ by its equilibrium value $\chi$, we obtain the driving
\begin{equation}
    S_{drive}=\int_C dt \int d^d\mathbf{r}\:\sin 2\chi \:h(t)\: \sigma(\mathbf{r})=\int_C dt \: \sin 2\chi \:h(t) \sigma_{\mathbf{k}=0}=\int_C dt \: j(t) \sigma_{\mathbf{k}=0}\:.
\end{equation}
The longitudinal staggered field couples linearly to the zero-momentum Higgs fluctuation.

For a field polarized transverse to the ordered moment,
\begin{equation}    
H_{\text{drive}}=\sum_j h(t)(-1)^{j} (S^x_{1,j}-S^x_{2,j})\:,
\end{equation}
 the same procedure yields
\begin{equation}
    S_{drive}=\int_C dt \: \sin 2\chi \:h(t) \pi_{\mathbf{k}=0}\:.
\end{equation}
The transverse staggered field couples linearly to the zero-momentum pseudo-Goldstone fluctuation. This excites the pseudo-Goldstone mode at zero momentum.

\section{Two-Pulse Third-Order Response}\label{sec:3rdresp}
We provide here the derivation of the nonlinear signal used in the main text. The observable is measured at $t+\tau$ where $\tau >0$ is the pulse separation and $t>0$ is the time after the second pulse. In general form, the signal reads
\begin{equation}   \braket{\varphi(t,\tau)}=\iiint dt_1 dt_2 dt_3 \chi^{(3)}(t+\tau-t_1, t+\tau-t_2, t+\tau-t_3)j(t_1)j(t_2)j(t_3)\:,
\end{equation}
where $\chi^{(3)}$ is the third-order susceptibility and $j(t)$ is the driving field.

The driving consists of two pulses with the same temporal profile,
\begin{equation}
    j(t')=f(t')+f(t'-\tau)\:.
\end{equation}
For the idealized case of Dirac delta pulses,
\begin{equation}    j(t')=h_A\delta(t')+h_B\delta(t'-\tau)\:.
\end{equation}
After the integration one obtains eight terms which are proportional to $h_A^3$, $h_B^3$, $h_A^2h_B$ and $h_Ah_B^2$.
The self-nonlinearities proportional to $h_A^3$ and $h_B^3$ can be removed by subtracting the responses measured with pulse $A$ or pulse $B$ alone, leaving only the mixed contributions
\begin{equation}   \braket{\varphi(t,\tau)}_{h_Ah_B^2}(t,\tau)= 3\chi^{(3)}(t+\tau,t,t)\:,
\end{equation}
\begin{equation}    \braket{\varphi(t,\tau)}_{h_A^2h_B}(t,\tau)= 3\chi^{(3)}(t+\tau,t+\tau,t)\:,
\end{equation}
where $\chi^{(3)}$ is a symmetrized function of the arguments.

\section{Nonlinear response of a Pair-Driven Scalar Field}\label{sec:resppair}
We consider a non-interacting relativistic scalar field theory describing a real scalar field 
$\varphi$. The dynamics are governed by the action
\begin{equation}
    S_0[\varphi] = \frac{1}{2g}\int_C dt \int d^d\mathbf{r}\left[ \left(\partial_t \varphi\right)^2 -\left(\nabla \varphi\right)^2  - m^2\varphi^2\right] \:,
\end{equation}
where $C$ denotes the Keldysh contour. 
We consider a driving protocol that couples to pairs of excitations. The driving term then reads
\begin{equation}
    S_{drive}[\varphi,j] =\int_C dt \int d^d\mathbf{r}\: j \varphi^2 = \int_{-\infty}^{+\infty} dt \int d^d\mathbf{r}\left[ 4 j^{cl}\varphi^{q}\varphi^{cl}+2j^q\left(\varphi^{cl}\right)^2 + 2 j^q \left(\varphi^q\right)^2\right]\:.
\end{equation}
This form follows from the Keldysh rotation $\varphi^{\pm}=\varphi^{\text{cl}}\pm\varphi^{\text{q}}$ and $j^{\pm}=j^{cl}\pm j^q$, with $+$ and $-$ referring to the forward and backward branches of the contour.

The partition function of the driven system is
\begin{equation}
    Z[j^{cl},j^q]=\int D[\varphi^{cl},\varphi^{q}]e^{iS_0[\varphi^{cl},\varphi^q]+iS_{drive}[\varphi^{cl},\varphi^{q},j^{cl},j^q]}\:.
\end{equation}
Correlation and response functions are obtained by functional differentiation with respect to the sources $j^{cl}$ and $j^q$.
We perform the pair measurement, i.e we measure $\varphi^2$. We note that although the field theory is Gaussian , both the drive and the measured pair observable are quadratic in $\varphi$, allowing a nonzero third-order response. In Keldysh formalism the measured field is given by $\braket{(\varphi^{cl}(t))^2}$ and the response functions are obtained by differentiating with respect to physical sources $j^{cl}$. Therefore, the third-order nonlinear response is given by

\begin{equation}
\begin{gathered}
    \chi^{(3)} (t_1,t_2,t_3,t_4) = \frac{\delta^3\braket{\left(\varphi^{cl}(t_1)\right)^2}}{\delta j^{cl}(t_2)\delta j^{cl}(t_3)\delta j^{cl}(t_4)} = -\frac{i}{2}\frac{\delta^4 Z}{\delta j^{q}(t_1)\delta j^{cl}(t_2)\delta j^{cl}(t_3)\delta j^{cl}(t_4) }\\
    = -64i\braket{\varphi^{cl}(t_1)\varphi^{cl}(t_1) \varphi^q(t_2)\varphi^{cl}(t_2)\varphi^q(t_3)\varphi^{cl}(t_3)\varphi^q(t_4)\varphi^{cl}(t_4)}\:,
\end{gathered}
\end{equation}
Here we used that
\begin{equation}
    \begin{gathered}        \frac{\delta^3\braket{\left(\varphi^{q}(t_1)\right)^2}}{\delta j^{cl}(t_2)\delta j^{cl}(t_3)\delta j^{cl}(t_4)} = 0\:
    \end{gathered}
\end{equation}
because
\begin{equation}
    \begin{gathered}
        \braket{\varphi^{q}(t_1)\varphi^{q}(t_1) \varphi^q(t_2)\varphi^{cl}(t_2)\varphi^q(t_3)\varphi^{cl}(t_3)\varphi^q(t_4)\varphi^{cl}(t_4)}=0\:.
    \end{gathered}
\end{equation}
Every Wick contraction of this term requires a quantum–quantum propagator, which vanishes in the Keldysh basis.

\begin{figure}[h!]
\centering
\includegraphics[width=12cm] {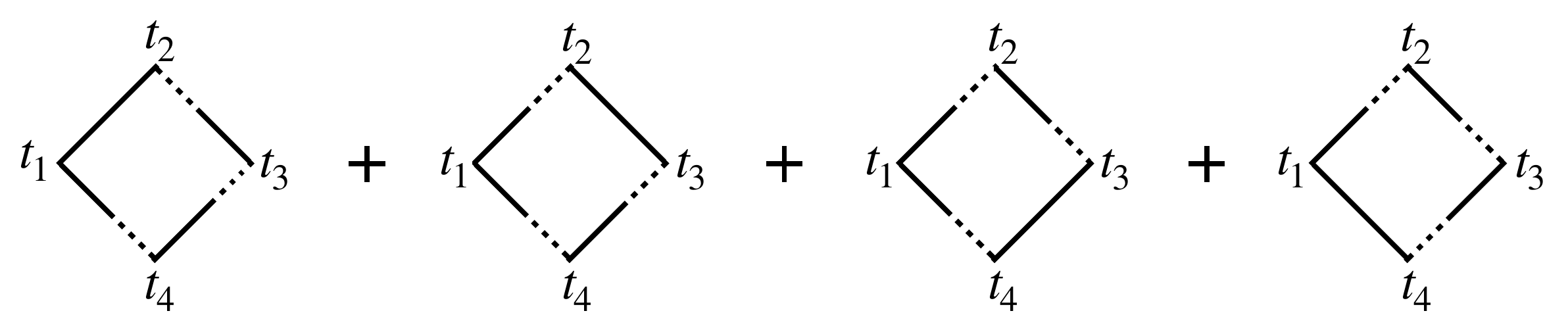}
\caption{Feynman diagrams contributing to the third-order nonlinear response function $\chi^{(3)} (t_1,t_2,t_3,t_4)$ of the pair-driven scalar field. Solid lines denote classical fields $\varphi_{cl}$
 and dashed lines denote quantum fields $\varphi_{q}$ in the Keldysh basis. The vertices correspond to the pair-driving interaction $\propto \varphi^2$. The four diagrams shown represent the inequivalent contractions of fields; additional contributions are obtained by permutations of the interaction times 
($t_2$, $t_3$, $t_4$).} \label{cube1}
\end{figure}

The third-order response can be evaluated exactly using Wick’s theorem since the theory is Gaussian. Each response function can be expressed as products of Keldysh Green’s functions. The four inequivalent diagrams are shown in Fig.~\ref{cube1}; permutations of the three interaction times ($t_2$,$t_3$,$t_4$)  generate the remaining terms.

The Green's functions in the frequency domain are given by~\cite{Kamenev2023, salvador2025}
\begin{equation} \label{RGF}
    D_0^{R}(k,\omega)=\frac{1}{2}\frac{g}{(\omega+i\eta)^2-\varepsilon_k^2}\:,
\end{equation}
\begin{equation} \label{KGF}
\begin{gathered}
    D_0^{K}(k,\omega)=- g \frac{i\pi}{2\varepsilon_k}\coth\left(\frac{\omega}{2T}\right)\left[\delta(\omega-\varepsilon_k)-\delta(\omega+\varepsilon_k)\right]\:.
\end{gathered}
\end{equation}
We assume that the perturbation is sufficiently weak that deviations from the equilibrium distribution can be neglected. We also use the on-shell approximation for the Keldysh Green’s function, justified by the narrow linewidths of the Goldstone excitations.
The corresponding expressions in the time domain are
\begin{equation}
    D_0^R(k,t) =\int_{-\infty}^{+\infty}\frac{d\omega}{2\pi} e^{-i\omega t}D_0^R(k,\omega)=g\frac{i}{4\varepsilon_k}\theta(t)\left(e^{i\varepsilon_k t}-e^{-i\varepsilon_k t}\right)\:,
\end{equation}
\begin{equation}
    D_0^K(k,t)=\int_{-\infty}^{+\infty}\frac{d\omega}{2\pi}e^{-i\omega t} D_0^K(\omega) =g \frac{i}{4\varepsilon_k}\coth\left(\frac{\varepsilon_k}{2T}\right)\left(e^{i\varepsilon_k t}+ e^{-i\varepsilon_k t}\right)\:.
\end{equation}

To compute the nonlinear signal we introduce the time differences $s_n = t_n -t_{n+1}$, $n=1,2,3$. 
Consider the pathway where the system interacts once with the first pulse and twice with the second pulse so the signal is proportional to $h_Ah_B^2$. This corresponds to $(s_1,s_2,s_3) =(t,0,\tau)$. The resulting nonlinear response is
\begin{equation}
    \chi^{(3)}(t,0,\tau) \propto \theta(t)\theta(\tau) \sum_{\mathbf{k}} \frac{1}{\varepsilon_k^4}\coth\left(\frac{\varepsilon_k}{2T}\right)\left\{\sin\left[2\varepsilon_k(t+\tau)\right]-2\sin\left[2\varepsilon_k\tau\right]-\sin\left[2\varepsilon_k(t-\tau)\right]\right\}\:.
\end{equation}
When the system follows the other path $(s_1,s_2,s_3) =(t,\tau, 0)$ the nonlinear response ($\propto h_A^2h_B$) is given by
\begin{equation}
    \chi^{(3)}(t,\tau,0) \propto \theta(t)\theta(\tau) \sum_{\mathbf{k}} \frac{1}{\varepsilon_k^4}\coth\left(\frac{\varepsilon_k}{2T}\right) \left\{\sin\left[2\varepsilon_k(t+\tau)\right]-\sin\left[2\varepsilon_k t\right]-\sin\left[2\varepsilon_k\tau\right]\right\}\:.
\end{equation}
The term $\propto \sin{\left[2\varepsilon_k(t-\tau)\right]}$ produces the rephasing peak while the part $\propto \sin{\left[2 \varepsilon_k (t+\tau)\right]}$ generates the non-rephasing signal.
A similar result was obtained in~\cite{Hart2023} for Majorana fields.

\begin{figure}[h!] 
\centering
\includegraphics[width=10cm] {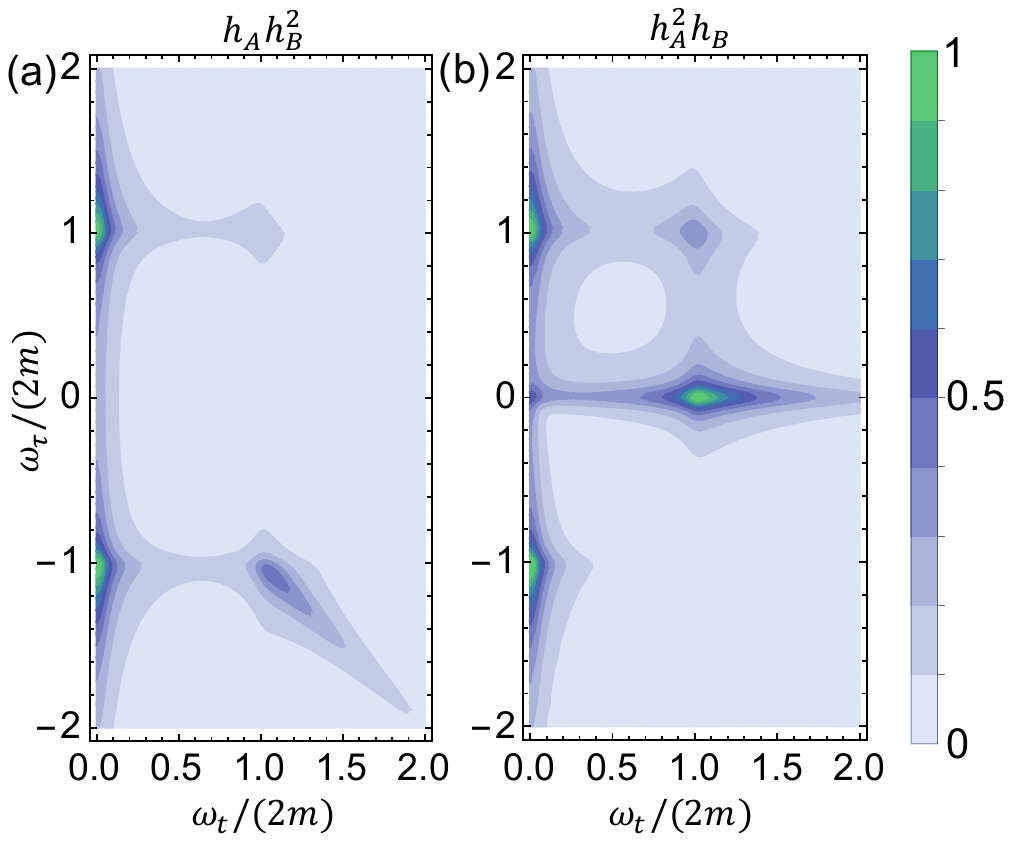}
\caption{Two-dimensional nonlinear spectra $\chi^{(3)} (\omega_t,\omega_{\tau})$ of the pair-driven scalar bosonic model for different path ways: (a) the systems interacts once with the first pulse and twice with the second pulse; (b) the system interacts twice with the first pulse and once with the second pulse. The small phenomenological damping $\eta = 0.04$ is added to the system. The non-peak appears at frequencies associated with pair-excitation threshold $2m$. The rephasing peak which is located along the diagonal $-\omega_t=\omega_{\tau}$ reflects the presence of the continuum of states. The temperature is fixed at $T/(2m)=0.1$.} \label{2Dmap_cube}
\end{figure}

The two-dimensional Fourier transform of the response function yields the frequency-resolved nonlinear spectra shown in Fig.~\ref{2Dmap_cube}. These maps display the nonlinear response as a function of
($\omega_t$, $\omega_{\tau}$). The structure of the peaks reflects the dispersion relation $\varepsilon_k=\sqrt{k^2+m^2}$.
Characteristic resonances appear at frequencies corresponding to two-particle excitation energies, which arise naturally due to the pair-driving mechanism.

\section{Higgs-Driven Response of the $O(N)$ field theory}\label{sec:Higgsresp}
The nonlinear response of the system is evaluated using the Keldysh formalism. In contrast to the scalar model considered previously, here the external field couples linearly to the Higgs degree of freedom. The driving term therefore excites amplitude oscillations of the order parameter, which subsequently interact with the phase (pseudo-Goldstone) modes.
The source couples to the Higgs field through
\begin{equation}
\begin{gathered}
    S_{drive} =\int_C dt \int d^2\mathbf{r}\: j \sigma 
    = 2\int_{-\infty}^{+\infty} dt \int d^2\mathbf{r}(j^{cl}\sigma^q+j^q\sigma^{cl})\:.
\end{gathered}
\end{equation}
Here we retain the resonant interaction describing the decay of a Higgs mode into two pseudo-Goldstone modes. We discuss the effect of the other possible resonant interaction separately below. The interaction term is thus
\begin{equation}
\begin{gathered}
    S_{int}=\frac{\kappa}{g}\int_C dt\int d^2\mathbf{r} \sigma\:\boldsymbol{\pi}^2\\
    = \frac{\kappa}{g}\int_{-\infty}^{+\infty} dt\int d^2 \mathbf{r} \left[4\sigma^{cl}\pi^{cl}_x\pi^q_x + 2 \sigma^q\left(\pi^{cl }_x\right)^2+2\sigma^q \left(\pi^{q}_x\right)^2\right] + \frac{\kappa}{g}\int_{-\infty}^{+\infty} dt\int d^2 \mathbf{r} \left[4\sigma^{cl}\pi^{cl}_y\pi^q_y + 2 \sigma^q\left(\pi^{cl }_y\right)^2+2\sigma^q \left(\pi^{q}_y\right)^2\right]\:,
\end{gathered}
\end{equation}
where $\kappa=-m_0^2r/(2\sqrt{N})$ is the effective coupling constant that controls the strength of the Higgs–Goldstone interaction. 

The partition function of the driven system is therefore written as
\begin{equation}
    Z[j^{cl},j^q]=\int D[\sigma^{cl},\sigma^{q},\pi^{cl},\pi^{q}]e^{iS[\sigma^{cl},\sigma^{q},\pi^{cl},\pi^{q}]+iS_{drive}[\sigma^{cl},\sigma^{q},\pi^{cl},\pi^{q},j^{cl},j^q]}\:,
\end{equation}
where $S[\sigma^{cl},\sigma^{q},\pi^{cl},\pi^{q}]=S_0[\sigma^{cl},\sigma^{q},\pi^{cl},\pi^{q}]+S_{int}[\sigma^{cl},\sigma^{q},\pi^{cl},\pi^{q}]$ with $S_0$ given by Eq.~\eqref{action_SM}.
Correlations and response functions are obtained by differentiating $Z[j]$ with respect to the source fields. In evaluating the responses we employ the Green’s functions of the free theory given by Eqs.~\eqref{RGF} and~\eqref{KGF} with dispersions $\varepsilon_k^{\sigma}=\sqrt{m_0^2r^2+k^2}$ and $\varepsilon_k^{\pi}=\sqrt{A/2+k^2}$.

\begin{figure}[h!] 
\centering
\includegraphics[width=12cm] {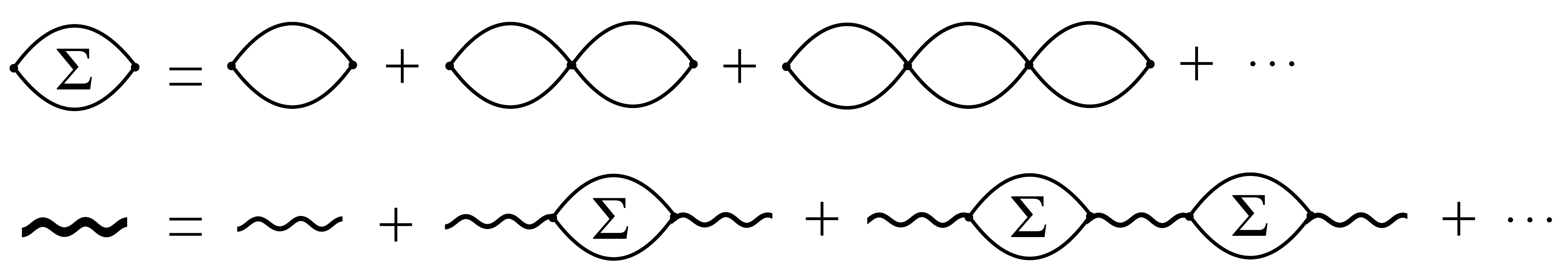}
\caption{Diagrammatic resummation of the Higgs self-energy and propagator. Top: the self-energy $\Sigma$ is obtained by resumming the pseudo-Goldstone bubble-chain diagrams arising from the quartic interaction. Bottom: Dyson expansion of the dressed Higgs propagator in terms of the bare propagator and self-energy insertions. Solid lines denote bare pseudo-Goldstone propagators; thin and thick wavy lines denote bare and dressed Higgs propagators, respectively. The diagrams are shown schematically; the calculations are performed within the Keldysh formalism.}\label{self-energy_diagram}
\end{figure}

Because the Higgs field couples to pairs of pseudo-Goldstone modes, the Higgs propagator acquires a self-energy correction arising from the pseudo-Goldstone loop. In the random-phase approximation (RPA) the dressed Higgs Green’s function takes the form
\begin{equation}
    D^{\sigma R}(k=0,\omega)=\frac{1}{\left(D^{\sigma R}_0(k=0,\omega)\right)^{-1}-\Sigma(k=0,\omega)}\:.
\end{equation}
We retain the zero-momentum component of the continuum Higgs field because the staggered drive couples only to this component.
We calculate the Higgs self-energy within the large-$N$ approximation, resumming the bubble-chain diagrams generated by the quartic Goldstone interaction. The corresponding contribution to the action is 
\begin{equation}
\tilde{S}_{int}=\frac{\tilde{\kappa}}{g}\int d^Dx\:\boldsymbol{\pi}^4 = \frac{\tilde{\kappa}}{g}\sum_{i,j=x,y}\int d^Dx\:8\pi^{cl}_i\pi^q_i((\pi^{cl}_j)^2+(\pi^q_j)^2)\:,
\end{equation}
with $\tilde{\kappa}=-m_0^2/(8N)$. 
The resulting resummed self-energy is given by
\begin{equation}
    \Sigma(\omega)= \frac{\Pi(\omega)}{1-\frac{g}{2 m_0^2r^2}\Pi(\omega)}\:,
\end{equation}
where $\Pi(\omega)$ is the bare Goldstone-bubble contribution arising from the Higgs–Goldstone interaction. For the diagrammaric representation see Fig.~\ref{self-energy_diagram}. The same calculation but in the equilibrium formalism was performed in Ref.~\cite{Podolsky2011}. 
At zero external momentum, it is given by
\begin{equation} \label{bare_bubble}
\begin{gathered}    
\Pi(\omega)=\Pi(k=0,\omega)=\frac{32i\kappa^2}{g^2} \sum_{k} \int \frac{d \Omega}{2\pi} D_0^{\pi R}(\Omega) D_0^{\pi K}(\omega-\Omega)
    = -\frac{2\kappa^2}{\pi} \frac{\arctan \left(\frac{\eta -i\omega}{2 m}\right)}{\eta-i\omega}\:.
\end{gathered}
\end{equation}
The additional factor of two in the derivation originates from the presence of two degenerate pseudo-Goldstone modes in the $O(N)$ model for $N=3$.
In all plots, we retain only the imaginary part of the Higgs self-energy as the value of the real part which produces the shift is unreliable within the non-self-consistent RPA.

\begin{figure} [h]
\centering
\includegraphics[width=16cm] {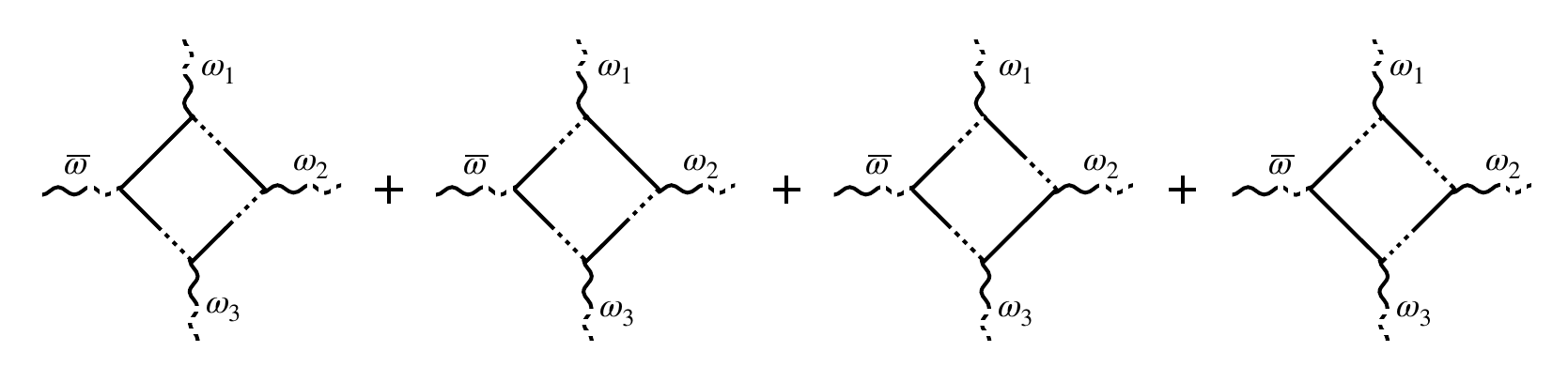}
\caption{Feynman diagrams contributing to the third-order nonlinear response function $\chi^{(3)} (\omega_1,\omega_2,\omega_3)$ of the $O(N)$ field theory with the driven and measured Higgs field. The curly line denotes the dressed Higgs propagator while the straight line shows the pseudo-Goldstone field. Solid lines denote classical fields
 and dashed lines denote quantum fields in the Keldysh basis. The four diagrams shown represent the inequivalent contractions of fields; additional contributions are obtained by permutations of the frequencies 
($\omega_1$, $\omega_2$, $\omega_3$).}\label{chi3}
\end{figure}

The linear response within the Keldysh formalism is obtained as
\begin{equation}
    \begin{gathered}
        \chi^{(1)}(t_1,t_2) = \frac{\delta \braket{\sigma^{cl}(t_1)}}{\delta j^{cl}(t_2)}=-\frac{i}{2}\frac{\delta^2 Z}{\delta j^q(t_1) \delta j^{cl}(t_2)} = -\frac{i}{2}(2i)^2 \braket{\sigma^{cl}(t_1) \sigma^q(t_2)}=2i\braket{\sigma^{cl}(t_1) \sigma^q(t_2)} = -2 D^{\sigma R}(t_1,t_2)\:.
    \end{gathered}
\end{equation}
The third-order susceptibility within the Keldysh formalism is defined as
\begin{equation}
    \begin{gathered}
        \chi^{(3)} (t_1,t_2,t_3,t_4) = \frac{\delta^3\braket{\sigma^{cl}(t_1)}}{\delta j^{cl}(t_2)\delta j^{cl}(t_3)\delta j^{cl}(t_4)}\:. 
    \end{gathered}
\end{equation}
Using the generating functional obtains
\begin{equation}
    \begin{gathered}
        \chi^{(3)} (t_1,t_2,t_3,t_4) = -\frac{i}{2}\frac{\delta^4 Z}{\delta j^{q}(t_1)\delta j^{cl}(t_2)\delta j^{cl}(t_3)\delta j^{cl}(t_4)}
        = -\frac{i}{2}(2i)^4\braket{\sigma^{cl}(t_1)\sigma^q(t_2)\sigma^q(t_3)\sigma^q(t_4)}\\
        =(2i)^3\braket{\sigma^{cl}(t_1)\sigma^q(t_2)\sigma^q(t_3)\sigma^q(t_4)}\:.
    \end{gathered}
\end{equation}
This expression shows that the response is determined by a four-point correlation function involving one classical and three quantum Higgs fields. The corresponding perturbative contributions can be represented diagrammatically. The leading-order diagrams are shown in Fig.~\ref{chi3}. Each vertex represents the interaction $\sigma \pi^2$.

\begin{equation}
\begin{gathered}
    \chi^{(3)}(\omega_1,\omega_2,\omega_3)\propto \frac{\kappa^4}{g^4}D^{\sigma R}(k=0,\overline{\omega})D^{\sigma R}(k=0,\omega_1) D^{\sigma R}(k=0,\omega_2)D^{\sigma R}(k=0,\omega_3)\\\Bigg(\sum_k \int \frac{d\Omega}{2\pi}D_0^{\pi K}(k,\Omega)D_0^{\pi R}(k,\omega_1+\Omega)D_0^{\pi R}(k,\omega_1+\omega_2+\Omega)D_0^{\pi R}(k,\overline{\omega}+\Omega)\\
    +\sum_k \int \frac{d\Omega}{2\pi}D_0^{\pi R}(k,-\Omega)D_0^{\pi K}(k,\omega_1+\Omega)
    D_0^{\pi R}(k,\omega_1+\omega_2+\Omega)D_0^{\pi R}(k,\overline{\omega}+\Omega)\\
    +\sum_k \int \frac{d\Omega}{2\pi}D_0^{\pi R}(k,-\Omega)D_0^{\pi R}(k,-\omega_1-\Omega)
    D_0^{\pi K}(k,\omega_1+\omega_2+\Omega)D_0^{\pi R}(k,\overline{\omega}+\Omega)\\
    +\sum_k \int \frac{d\Omega}{2\pi}D_0^{\pi R}(k,-\Omega)D_0^{\pi R}(k,-\omega_1-\Omega)
    D_0^{\pi R}(k,-\omega_1-\omega_2-\Omega)D_0^{\pi K}(k,\overline{\omega}+\Omega)\Bigg) \\
    + \text{permutations of } (\omega_1,\omega_2,\omega_3)\:,
\end{gathered}
\end{equation}
where $\overline{\omega}=\omega_1+\omega_2+\omega_3$.

\section{Nonrephasing peak}\label{sec:nonrephresp}
In this section we explore the nonrephasing peak using a simplified model of two coupled collective modes. The upper mode $\sigma$ couples to pairs of lower-energy modes $\boldsymbol{\pi}$, allowing the decay $\sigma\to\boldsymbol{\pi}^2$. The action reads
\begin{equation}
    \begin{gathered}
          S=\frac{1}{2g}\int d^Dx\Bigg[(\partial_{0}\sigma)^2-\sum_{\alpha=1}^d(\partial_{\alpha}\sigma)^2
+(\partial_{0}\boldsymbol{\pi})^2-\sum_{\alpha=1}^d(\partial_{\alpha}\boldsymbol{\pi})^2
         -m_0^2r^2\sigma^2-\frac{A}{2}\boldsymbol{\pi}^2\Bigg] +\frac{\kappa}{g}\int d^Dx\:\sigma \boldsymbol{\pi}^2\:,       
    \end{gathered}
\end{equation}
Since this simplified action contains no quartic interaction $\boldsymbol{\pi}^4$, no bubble-chain resummation is required. Within the bubble approximation, the $\sigma$ self-energy is therefore $\Sigma(\omega)=\Pi(\omega)$, where $\Pi(\omega)$ is given by Eq.~\eqref{bare_bubble}, evaluated at zero momentum in $d=2$.

\begin{figure} [h] 
\centering
\includegraphics[width=17cm] {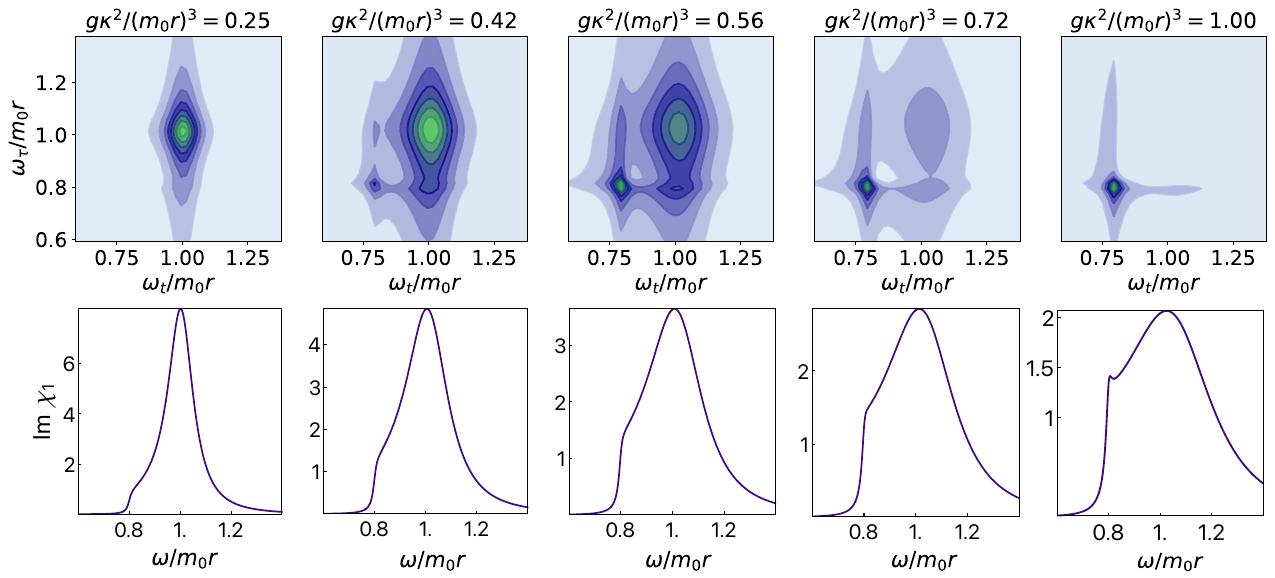}
\caption{Nonrephasing sector for different interaction strength and the corresponding linear response of the upper lying modes $\sigma$. The upper panels show the evolution of the 2D maps with increasing coupling $g\kappa^2$. The lower panels display the linear response $\text{Im}\chi_1$ which broadens with increasing interaction with $\boldsymbol{\pi}$ modes. The masses of the modes and the phenomenological decay rate are fixed to $m_0^2r^2=1$, $A/2=m^2=0.16$ and $\eta=0.01$, respectively.  For this plot, we consider the pathway in which the system interacts once with the first pulse and twice with the second pulse. } \label{NonRephPeak}
\end{figure}

In Fig.~\ref{NonRephPeak} we plot the 2D maps by varying the interaction coupling constant between the $\sigma$ and $\boldsymbol{\pi}$ fields. We see that as the coupling increases, the interaction between the $\sigma$ mode and the $\boldsymbol{\pi}$ modes strengthens. As a result, we have a pronounced peak at the frequencies corresponding to the $\sigma$-mode mass for small coupling constant and at the frequencies corresponding to the twice $\pi$-mode mass for large coupling constant. As a reference point, we can examine the linear response of the $\sigma$ mode (see lower panel in Fig.~\ref{NonRephPeak}). While the linear response exhibits a broadening of $\mathrm{Im}(\chi_1)$—reflecting enhanced coupling to the low-laying modes—it does not provide a clear, distinctive from other processes, indication of their actual excitation. In contrast, the 2D maps display a separate peak whose appearance depends explicitly on the interaction strength, offering a direct signature of the $\pi$-modes excitation.

The full Higgs–Goldstone model described by Eq.~\eqref{action_SM} additionally contains quartic Goldstone interactions, which require the bubble-chain resummation of the Higgs self-energy. For the parameters obtained from the microscopic model, the resulting linear-response spectral weight near the two-pseudo-Goldstone threshold is insufficient to produce a distinct Goldstone peak. Thus, while the simplified model demonstrates the mechanism underlying this feature, its visibility depends on the parameters and the effects of the additional interactions.

\section{Longitudinal and Radial Responses in the Gapless Goldstone Limit}
\label{app:longitudinal_goldstone_largeN}
In this section, we review the difference between the longitudinal and radial parameterizations of the order parameter discussed in Ref.~\cite{Podolsky2011} and  the emergent singularities. We note that in this work we consider the gapped pseudo-Goldstone modes and this section only sets the basis for the possible extension to the case of the gapless Goldstone modes.

We start with considering an $O(N)$ order parameter $
\boldsymbol\Phi=(\Phi_1,\Phi_2,\ldots,\Phi_N)
$
in the symmetry-broken phase. First we discuss the Cartesian longitudinal parametrization. We choose the ordered direction to be the first component and write
\begin{equation}
\langle\boldsymbol\Phi\rangle=(M,0,\ldots,0),\qquad \Phi_1=M+\sigma,\qquad \Phi_a=\pi_a,\quad a=2,\ldots,N.
\end{equation}
Here $\sigma$ is the Cartesian longitudinal fluctuation and $\pi_a$ are the transverse Goldstone modes.

Before discussing the Ward identity, let us define the notation for the exact vertices. Given a source $J_i(x)$ coupled to $\Phi_i(x)$, the generating functional of connected correlators is
$
W[J]=\log Z[J],
$
and the classical field is
$
\varphi_i(x)=\delta W[J]/\delta J_i(x)=\langle \Phi_i(x)\rangle_J .
$
The effective action $\Gamma[\varphi]$ is the Legendre transform of $W[J]$,
$
\Gamma[\varphi]=\int_x J_i(x)\varphi_i(x)-W[J],
$
with $J$ understood as a functional of $\varphi$. Its functional derivatives define the exact one-particle-irreducible vertices,
\begin{equation}
\Gamma_{i_1\cdots i_n}^{(n)}(x_1,\ldots,x_n)=\frac{\delta^n\Gamma[\varphi]}{\delta\varphi_{i_1}(x_1)\cdots\delta\varphi_{i_n}(x_n)}.
\end{equation}
In particular, the exact two-point vertex $\Gamma_{ij}^{(2)}$ is the inverse of the connected two-point function. In momentum space,
$
\sum_k \Gamma_{ik}^{(2)}(q)G_{kj}(q)=\delta_{ij},
$
where
$
G_{ij}(q)=\langle \Phi_i(q)\Phi_j(-q)\rangle_c$.
Thus, for the longitudinal and transverse sectors,
$\Gamma_{\sigma\sigma}^{(2)}(q)=\chi_L(q)^{-1}$, $\Gamma_{\pi\pi}^{(2)}(q)=\chi_T(q)^{-1}$,
up to the trivial identity matrix in the transverse flavor indices. Therefore, when we write $\Gamma_{\sigma\sigma}^{(2)}(0)=0$, we mean that the exact inverse longitudinal susceptibility vanishes at zero momentum, equivalently that $\chi_L(0)$ diverges.

The important point is that the Cartesian longitudinal field is not identical to the true radial Higgs fluctuation. To see this, we write the field in amplitude-angle form,
\begin{equation}
\boldsymbol\Phi=(M+\rho_H)\hat n,\qquad \hat n^2=1,
\end{equation}
where $\rho_H$ denotes the true radial fluctuation. Parameterizing the unit vector by small transverse fluctuations gives a
$
\hat n_1=\sqrt{1-\boldsymbol\pi^2/M^2}\simeq 1-\boldsymbol\pi^2/(2M^2)$.
Therefore $
\Phi_1=(M+\rho_H)\hat n_1\simeq M+\rho_H-\frac{\boldsymbol\pi^2}{2M}$,
and hence
\begin{equation}
\sigma=\Phi_1-M\simeq \rho_H-\frac{\boldsymbol\pi^2}{2M}+\cdots .
\label{eq:sigma_polar_expansion}
\end{equation}
This purely geometrical identity is the origin of the infrared singularity of the longitudinal susceptibility. Indeed,
$
\chi_L(q)\equiv \langle\sigma(q)\sigma(-q)\rangle
$
contains the two-Goldstone contribution
\begin{equation}
\chi_L(q)\supset \frac{1}{4M^2}\langle \boldsymbol\pi^2(q)\boldsymbol\pi^2(-q)\rangle .
\end{equation}
At low energies this behaves as
\begin{equation}
\chi_L(q)\supset \frac{N-1}{4M^2}\int_k G_\pi(k)G_\pi(k+q).
\label{eq:longitudinal_goldstone_bubble}
\end{equation}
Since the Goldstone modes are massless in the absence of an explicit symmetry-breaking field, this bubble is infrared singular for spacetime dimension $D\leq4$.

One clean way to expose the Ward identity is to introduce a small external field $h$ along the ordering direction,
$
S_h=S-\int_x h\Phi_1(x).
$
The exact transverse Ward identity gives
\begin{equation}
\Gamma_{\pi\pi}^{(2)}(0)=m_\pi^2=\frac{h}{M}.
\label{eq:transverse_ward_identity}
\end{equation}
Thus the Goldstones acquire a small mass $m_\pi^2=h/M$, which vanishes as $h\to0^+$. The zero-momentum longitudinal susceptibility contains
\begin{equation}
\chi_L(0)\supset \frac{N-1}{4M^2}\int\frac{d^D k}{(2\pi)^D}\frac{1}{(k^2+m_\pi^2)^2}.
\end{equation}
The integral scales as
\begin{equation}
\int\frac{d^D k}{(2\pi)^D}\frac{1}{(k^2+m_\pi^2)^2}\sim m_\pi^{D-4}.
\end{equation}
Therefore, for $D<4$,
$\chi_L(0)\to\infty$ as $h\to0^+$.
Since the exact inverse longitudinal susceptibility is $\Gamma_{\sigma\sigma}^{(2)}(0)=\chi_L(0)^{-1}$,
we obtain the general infrared identity
\begin{equation}
\Gamma_{\sigma\sigma}^{(2)}(0)=0.
\label{eq:longitudinal_inverse_zero}
\end{equation}
This is the general statement. It should not be confused with a model-dependent parametrization of the self-energy. For example, if one writes the longitudinal susceptibility in the form
$
\chi_{\sigma\sigma}(q)=g/(q^2+m^2-g\Sigma_\sigma(q))$,
then Eq.~\eqref{eq:longitudinal_inverse_zero} implies $
m^2-g\Sigma_\sigma(0)=0$, or $\Sigma_\sigma(0)=m^2/g$. This last relation is therefore not the fundamental Ward identity. It is the translation of the general identity $\Gamma_{\sigma\sigma}^{(2)}(0)=0$ into a particular Dyson convention.

The physical interpretation is important. The vanishing of $\Gamma_{\sigma\sigma}^{(2)}(0)$ does not imply that the Higgs mode becomes a sharp massless particle. Rather, the Cartesian longitudinal susceptibility is dominated in the infrared by the two-Goldstone continuum contained in Eq.~\eqref{eq:sigma_polar_expansion}. The resulting low-energy structure is a branch cut, not an isolated pole. By contrast, the true scalar or radial response is less singular, because the radial field couples to Goldstones through derivative interactions. 

\section{Robustness of the rephasing ridge against additional resonant processes}\label{sec:robust}
\begin{figure} [h] 
\centering
\includegraphics[width=12cm] {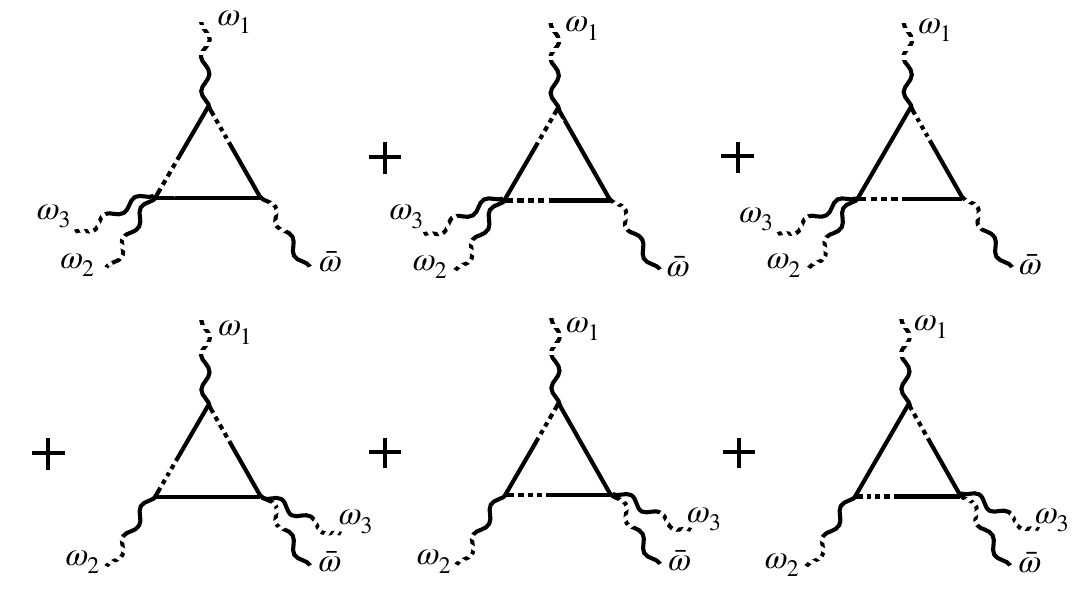}
\caption{Feynman diagrams of the triangular subset contributing to the third-order nonlinear response function $\chi_3(\omega_1,\omega_2,\omega_3)$ of the $O(N)$ field theory with the driven and measured Higgs field. The curly line denotes the dressed Higgs propagator while the straight line shows the pseudo-Goldstone field. Solid lines denote classical fields
 and dashed lines denote quantum fields in the Keldysh basis. The other diagrams are obtained by cyclic permutations of $(\omega_1,\omega_2,\omega_3)$. $\bar \omega =\omega_1+\omega_2+\omega_3$.} \label{triangle}
\end{figure}

\begin{figure} [h] 
\centering
\includegraphics[width=6cm] {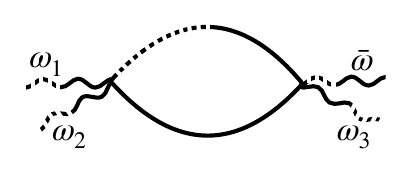}
\caption{Feynman diagrams of the bubble subset contributing to the third-order nonlinear response function $\chi_3(\omega_1,\omega_2,\omega_3)$ of the $O(N)$ field theory with the driven and measured Higgs field. The curly line denotes the dressed Higgs propagator while the straight line shows the pseudo-Goldstone field. Solid lines denote classical fields
 and dashed lines denote quantum fields in the Keldysh basis. The other diagrams are obtained by permutations of $(\omega_1,\omega_2,\omega_3)$. $\bar \omega =\omega_1+\omega_2+\omega_3$. }
\label{bubble}
\end{figure}

\begin{figure} [h] 
\centering
\includegraphics[width=7cm] {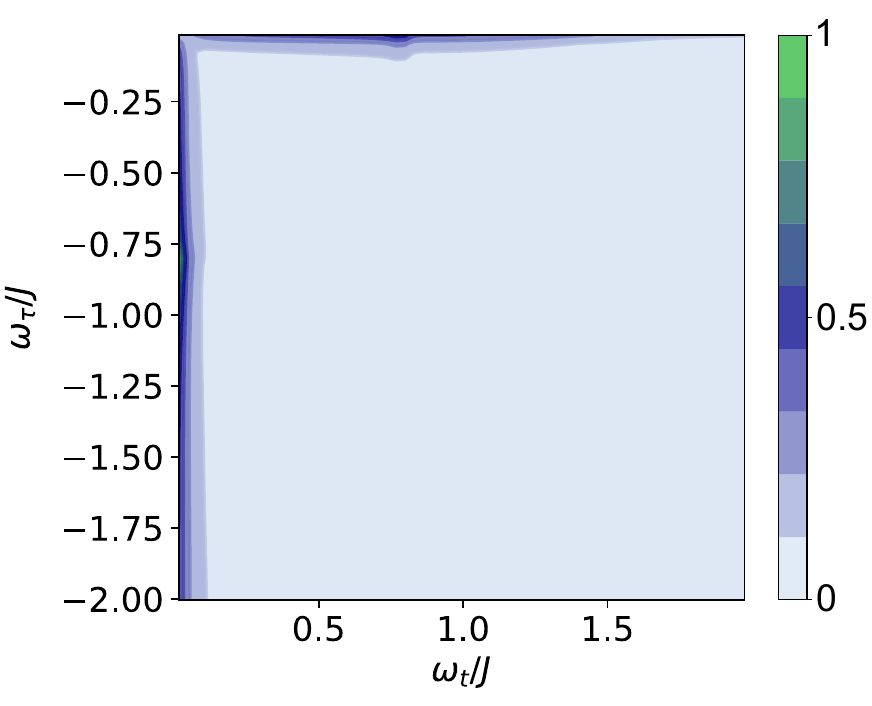}
\caption{The rephasing sector of the 2D map given by triangular diagrams without external legs. The pseudo-Goldstone mass is $0.4$, $\eta=0.02$. }
\label{rephasing_sector}
\end{figure}

We now examine whether the additional interaction vertices modify the rephasing signature identified in the preceding sections. We drive the zero-momentum component of the continuum Higgs field. The $O(N)$ field theory model contains two resonant interaction terms for $\sigma_{k=0}$. If one restricts the consideration only to these terms the interaction part of the action reads as
\begin{equation}
S_{int}=\alpha_1\int_C dt\int d^2\mathbf{r} \:\sigma\:\boldsymbol{\pi}^2 + \alpha_2\int_C dt\int d^2\mathbf{r}\: \sigma^2\:\boldsymbol{\pi}^2\:.
\end{equation}
The cubic vertex \(\sigma\boldsymbol{\pi}^2\) generates the box diagrams analyzed above. Including the quartic vertex \(\sigma^2\boldsymbol{\pi}^2\) additionally generates triangular diagrams with two cubic vertices and one quartic vertex, and bubble diagrams with two quartic vertices.
 Fig.~\ref{triangle} and Fig.~\ref{bubble} show the triangular and bubble subsets, respectively. Fig.~\ref{rephasing_sector} shows the contribution to the rephasing sector of the 2D map by triangular diagrams, the calculation was done without external legs as they act purely as filters. One can see that there is no extended rephasing ridge along $\omega_t=-\omega_{\tau}$. This observation is supported by analytical expressions 
 \begin{equation}
    \chi^{(3)}_{\text{triangle}}(t,0,\tau) \propto \theta(t)\theta(\tau) \sum_{\mathbf{k}} \frac{1}{\varepsilon_k^3}\coth\left(\frac{\varepsilon_k}{2T}\right)\left\{\cos\left[2\varepsilon_k \tau\right]-\cos\left[2\varepsilon(t+\tau)\right]\right\}\:,
\end{equation}
\begin{equation}
    \chi^{(3)}_{\text{triangle}}(t,\tau,0) \propto \theta(t)\theta(\tau) \sum_{\mathbf{k}} \frac{1}{\varepsilon_k^3}\coth\left(\frac{\varepsilon_k}{2T}\right)\left\{\cos\left[2\varepsilon_k \tau\right]-\cos\left[2\varepsilon(t+\tau)\right]\right\}\:,
\end{equation}
 where there is no rephasing term.
 
 The bubble contribution does not exhibit a distinct peak. Therefore, the rephasing ridge arising from the pair decay is robust.

\clearpage
\bibliography{bibliography}